\documentclass[11pt]{article}
\usepackage[left=1in,top=1in,right=1in,bottom=1in,head=.1in,nofoot]{geometry}

\usepackage{setspace,url,bm,amsmath,amssymb} 
\usepackage{float}
\usepackage{caption}
\usepackage{subcaption,siunitx,booktabs}
\usepackage{enumitem}
\usepackage{xr-hyper}
\usepackage{hyperref}
\hypersetup{
    colorlinks=true,
    linkcolor=blue,    
    citecolor=blue,    
    filecolor=magenta, 
    urlcolor=cyan,
}

\usepackage{multirow}
\usepackage{titlesec} 
\usepackage{rotating}
\titlelabel{\thetitle.\quad} 
\titleformat*{\section}{\bf\large}

\usepackage{graphicx} 
\usepackage{bbm}
\usepackage{latexsym}
\usepackage{color}
\usepackage{authblk}
\usepackage{amsthm}
\usepackage{amsfonts}
\usepackage{bm}
\usepackage{comment}
\usepackage{appendix}

\newtheorem{theorem}{Theorem}

\newtheorem{lemma}{Lemma}
\newtheorem{corollary}{Corollary}

\theoremstyle{definition}

\newtheorem{procedure}{PROCEDURE}

\theoremstyle{remark}

\usepackage{natbib} 
\bibpunct{(}{)}{;}{a}{}{,} 
\usepackage{enumitem}

\usepackage{etoolbox} 
\apptocmd{\sloppy}{\hbadness 10000\relax}{}{} 

\def\T{\textnormal{T}}
\def \E{\mathbb{E}}

\def\pr{\text{pr}}

\def \yim{y_i^{\mathrm{mis}}}
\def \yio{y_i^{\mathrm{obs}}}
\def \ym{{\mathbf y}^{\mathrm{mis}}}
\def \yo{{\mathbf y}^{\mathrm{obs}}}

\def \tauFP{\bm{\tau}^{\text{FP}}}
\def \tauSP{\bm{\tau}^{\text{SP}}}

\title{\bf Sensitivity analysis for Bayesian causal inference from randomized experiments with binary outcomes}

\author{Arkaprava Sanki and Tirthankar Dasgupta}

\affil{Department of Statistics, Rutgers University}

\begin{document}

\date{}

\doublespacing

\maketitle


\begin{abstract}

Bayesian inference for the finite-population average treatment effect in randomized experiments, under the missing data framework, requires assumptions regarding the dependence structure between potential outcomes. Although assuming independence leads to a simple imputation model for the missing outcomes, such an assumption is often unrealistic, thereby necessitating sensitivity analysis. However, selecting an appropriate sensitivity parameter to characterize the association between binary potential outcomes is nontrivial. Existing approaches to sensitivity analysis typically parameterize the dependence structure through the marginal and cell probabilities of a $2 \times 2$ contingency table. Such parameterizations impose constraints on the cell probabilities, which may become negative for certain values of the sensitivity parameter. Consequently, the sensitivity parameter cannot be varied independently of the marginal probabilities.

To address this limitation, we propose a Gaussian copula–based sensitivity analysis framework in which the dependence between binary potential outcomes is induced through the correlation parameter of an underlying bivariate normal distribution. Within this framework, we develop an imputation model for the missing outcomes and demonstrate the proposed sensitivity analysis procedure using real-world examples. We further extend the methodology to $2^K$ factorial experiments. 
\end{abstract}

\section{Introduction}
\label{sec:intro}

Design-based or randomization-based inference is a useful methodology for drawing inference on causal effects of treatments in a finite population setting \citep{Freedman2006, Freedman2008a}. As recognized by several experts \citep[e.g.][]{Abadie2020, Olsen2013},  a major advantage of such inference is that it applies even if the experimental units are not randomly sampled from a larger population, which is the case in many social science experiments. Bayesian model-based analysis \citep[][Ch.9]{dasguptarubin2026} of randomized experiments is a natural extension of design-based inference to incorporate uncertainty into potential outcomes. As observed by \cite{LiDingMealli2023} in a recent comprehensive review, \emph{``The Bayesian approach has several established advantages for general statistical analysis, including automatic uncertainty quantification, coherently incorporating prior knowledge, and offering a rich collection of advanced models for complex data''}.

The Bayesian approach to finite population causal inference, explained in detail in Section \ref{sec:notation}, involves postulating a hierarchical model for the potential outcomes, and then developing an imputation model for the missing outcomes conditional on the observed outcomes. For completeness, the postulated hierarchical model must incorporate information on the unknown association between the potential outcomes, which is not identifiable from the observed data. This problem calls for a sensitivity analysis \citep{LiDingMealli2023}, in which the unknown association parameters are varied and effects of such variation on the estimands of interest are examined. 

Binary outcomes are common in social, behavioral and biomedical experiments \citep[e.g.,][]{bissler2013everolimus, Libgober2020}. \cite{dingdasgupta2016} proposed a comprehensive Bayesian framework for drawing causal inference from two-armed randomized experiments with binary outcomes. Their proposed approach had two major components: (i) An imputation model for the missing potential outcomes assuming independent potential outcomes and (ii) a sensitivity analysis to explore the possible impact of the unknown association parameter on the posterior distribution of the estimand. One limitation of their proposed sensitivity analysis is, the parameterization proposed to capture the association between potential outcomes imposes constraints on the cell probabilities, which may become negative for certain combinations of the sensitivity parameter and the marginal probabilities. Consequently, the sensitivity parameter cannot be varied independently of the marginal probabilities.

$2^K$ factorial experiments that involve $K$ binary treatment factors, and therefore are natural extensions of two-armed experiments, have gained popularity in the social, behavioral and biomedical sciences in recent times. \cite{DPR2015} proposed a Bayesian approach for drawing causal inference from such designs when the outcome is continuous and can be modeled as a multivariate normal vector. When the outcome is binary, extending the Bayesian approach of \cite{dingdasgupta2016} to $2^K$ experiments under the assumption of independent potential outcomes is a natural and straightforward solution. However, extension of the sensitivity analysis is not straightforward, due to two reasons. First, construction of the joint probability model for the $2^K$ potential outcomes under this parametrization based on a ratio of conditional distributions of two potential outcomes is complex and non-intuitive as seen in \cite{lu2019bayesian}. Second, the dependence between marginal probabilities and the sensitivity parameters, which already exists for $K=1$, becomes more complex. 

To address this issue, we re-visit the problem of two-armed randomized experiments with binary outcomes and propose a new sensitivity analysis based on a Gaussian copula \citep{nelsen2006copulas,joe2014dependence}, inducing the association between the binary outcomes through the correlation parameter of a latent bivariate normal vector. We demonstrate how the proposed approach helps achieve better stability of the posterior mean of the average treatment effect (ATE) over the range of the sensitivity parameter compared to the previous approach.  We then extend this methodology to $2^K$ experiments, where the sensitivity parameter constitutes the covariance matrix of a $2^K$-variate normal distribution. We propose and demonstrate the application of space-filling designs \citep{santner2003design} to explore the feasible space of positive definite sensitivity matrices assuming two practically meaningful parsimonious correlation structures.

\citet{lu2019bayesian} extended the Bayesian finite-population
causal inference framework of \citet{dingdasgupta2016}
to $2^K$ factorial experiments with binary outcomes and
proposed a sensitivity analysis based on the dependence
model of \citet{oman2009binary}. In contrast, our approach
uses a Gaussian copula to characterize the joint distribution
of the potential outcomes, facilitating joint imputation of
the missing potential outcomes and systematic exploration
of structured sensitivity matrices.

Our contributions can be summarized as follows: (i) We propose an alternative sensitivity analysis to that of \cite{dingdasgupta2016}, which ensures asymptotic stability of the posterior mean of the ATE across the range of the proposed sensitivity parameter. We provide a theoretical justification of this stability. (ii) We develop a Gaussian copula-based sensitivity analysis
framework for Bayesian finite-population causal inference
from $2^K$ factorial experiments with binary outcomes,
allowing for joint imputation of the missing potential
outcomes under various dependence structures. (iii) We propose a novel, space-filling approach for exploration of the feasible space of positive definite sensitivity matrices assuming two practically meaningful parsimonious correlation structures.

The manuscript is organized as follows: in Section \ref{sec:notation}, we give an overview of Bayesian causal inference for finite population, especially for binary outcomes, and discuss the limitation of the existing sensitivity analysis procedure. In Section \ref{sec:model copula}, we introduce and describe the new Gaussian Copula based sensitivity analysis for binary treatments, extending the methodology to $2^K$ factorial experiments in Section \ref{sec:factorial}. In Section \ref{sec:real data example}, we demonstrate application of the proposed methodology by analyzing an audit experiment conducted to assess the effect of racial discrimination on access to justice. Some concluding remarks and potential research problems are presented in Section \ref{sec:discussion}.

\section{Bayesian causal inference for finite population} \label{sec:notation}

We consider a finite population of $N$ experimental units. Under the Stable Unit Treatment Value Assumption or SUTVA \citep{rubin1980}, unit $i = 1, \ldots, N$ is assumed to have two binary potential outcomes $Y_i(0), Y_i(1)$ respectively under two treatments labeled 0 and 1. The unit-level treatment effects are defined as 
\begin{equation}
\tau_i = Y_i(1) - Y_i(0), \label{eq:unitlevel}
\end{equation}
and the finite population average treatment effect (ATE) is defined as the average of the unit-level treatment effects:
\begin{equation}
\tauFP = N^{-1} \sum_{i=1}^N \tau_i. \label{tauFP}    
\end{equation}
Let $W_i$ denote the indicator treatment assignment variable taking value one if unit $i$ received treatment 1 and zero otherwise. The observed outcome for unit $i$ can then be expressed as $y_i = W_i Y_i(1) + (1-W_i) Y_i(0)$. In a randomized experiment, the joint distribution of the assignment vector $\mathbf{W} = (W_1, \ldots, W_N)$ is known to the experimenter and is thus \emph{ignorable} from a Bayesian point of view \citep{rubin1978}. For $i=1, \ldots, N$, the outcome $\yio = Y_i(W_i)$ is observed and the outcome $\yim = Y_i(1-W_i)$ is missing. Let $\yo$ and $\ym$ respectively denote the $N$-dimensional vectors of observed and missing outcomes respectively. Also, let $\mathbf{w}=(w_1,\cdots,w_N)$ denote the observed assignment vector.

In the Bayesian framework proposed by \cite{rubin1978} and elaborated in Chapter 9 of \cite{dasguptarubin2026}, a hierarchical model $Y_i(0), Y_i(1) | \theta$ is postulated on the potential outcomes, where $\theta$ is an unknown parameter vector. Conditional on the model parameters, the vectors of potential outcomes are assumed to be independent across 
experimental units, while allowing for dependence between 
the potential outcomes within each unit. For an assumed prior distribution $\pr(\theta)$ of $\theta$, under an \emph{ignorable assignment mechanism} as defined in \cite{rubin1978}, one can obtain the posterior distribution of $\theta$ conditional on $\yo, \mathbf{w}$ as
\begin{equation}
\pr(\theta|\yo, \mathbf{w}) \propto \pr(\yo, \mathbf{w} | \theta) \ \pr(\theta), \label{eq:Bayes_posterior}
\end{equation}
from which the posterior predictive distribution of the missing outcomes conditional on the observed outcomes can be obtained as:
\begin{equation}
\pr(\ym | \yo, \mathbf{w}) = \int \pr(\ym | \yo, \mathbf{w}, \theta) \ \pr(\theta|\yo, \mathbf{w}) \ d \theta. \label{eq:imputationmodel}
\end{equation}
Using multiple imputations of the missing outcomes based on the distribution in (\ref{eq:imputationmodel}), one can obtain a posterior distribution of $\tauFP$ and consequently draw inference on the ATE. Next we demonstrate this methodology for binary outcomes.

\subsection{The special case of binary outcomes} \label{ss:binary model}

\cite{dingdasgupta2016} assumed that conditional on parameters $\pi_0$ and $\pi_1$, the binary potential outcomes $Y_i(0)$ and $Y_i(1)$ are distributed as Bernoulli random variables with parameters $\pi_0$ and $\pi_1$ respectively. The parameters $\pi_0$ and $\pi_1$ are assumed to follow independent Beta prior distributions with hyperparameters $(\alpha_0, \beta_0)$ and $(\alpha_1, \beta_1)$ respectively. The likelihood function of the parameters given the observed data $\yo$ is:
\begin{eqnarray}
\pr(\yo, \mathbf{w} | \theta) &\propto& \prod_{i:w_i=1} \pi_1^{\yio} (1- \pi_1)^{1- \yio} \prod_{i:w_i=0} \pi_0^{\yio} (1- \pi_0)^{1- \yio} \nonumber \\
&=& \pi_1^{n_{11}} (1-\pi_1)^{n_{10}} \pi_0^{n_{01}} (1- \pi_0)^{n_{00}},
\label{likelihood potential outcomes}
\end{eqnarray}
where $n_{11}, n_{10}, n_{01}$ and $n_{00}$ are the summary counts in a $2 \times 2$ representation of the binary data shown in Table \ref{tab:2-by-2}.

\begin{table}[ht]
\centering \caption{$2 \times 2$ table of observed binary outcomes and their marginal totals} \label{tab:2-by-2}
\begin{tabular}{|c|c|c|c|}
\hline
            & $y=1$      & $y = 0$    & Total    \\ \hline 
$W=1$ & $n_{11}$ & $n_{10}$ &  $N_1$ \\ \hline
$W=0$ & $n_{01}$  & $n_{00}$ &  $N_0$ \\ \hline
  Total  &  $n_{+1}$ &  $n_{+0}$ &  $N$      \\ \hline
\end{tabular}
\end{table}

Then, the posterior distribution of the parameters $\theta = (\pi_0, \pi_1)$ is:
\begin{eqnarray}
&& \pr(\pi_0, \pi_1 | \yo, \mathbf{w}) 
\propto \pi_1^{n_{11} + \alpha_1 - 1} (1-\pi_1)^{n_{10} + \beta_1 - 1} \pi_0^{n_{01} + \alpha_0 - 1} (1- \pi_0)^{n_{00} + \beta_0 - 1}, \label{eq:LEAPposterior}
\end{eqnarray}
i.e., conditional on $(\yo,\mathbf{W}=\mathbf{w})$, $\pi_0 \sim \text{Beta}(n_{01} + \alpha_0, n_{00} + \beta_0)$, $\pi_1 \sim \text{Beta}(n_{11} + \alpha_1, n_{10} + \beta_1)$ and they are independent aposteriori.

To obtain the imputation model \eqref{eq:imputationmodel}, we note that the first term within the integral equals
\begin{equation}
\pr(\yim | \yio, w_i, \pi_0, \pi_1) = \left \{ \begin{array}{ccc} 
\pr(Y_i(1) | Y_i(0), \theta) & \mbox{if} & w_i = 0  \\
\pr(Y_i(0) | Y_i(1), \theta) & \mbox{if} & w_i = 1. 
\end{array}
\right. \label{eq:post_pred}
\end{equation}

To obtain $\pr(\yim | \yio, w_i, \pi_0, \pi_1)$ from (\ref{eq:post_pred}), we need to derive the conditional distributions of $Y_i(1) | Y_i(0), \pi_0, \pi_1$ and $Y_i(0) | Y_i(1), \pi_0, \pi_1$. Such conditional distributions can be obtained from the joint model of $(Y_i(0), Y_i(1) | \pi_0, \pi_1)$. If the potential outcomes $Y_i(0)$ and $Y_i(1)$ are assumed independent, equation (\ref{eq:post_pred}) simply reduces to 
\begin{equation}
\yim| \yio, W_i=w_i, \pi_0, \pi_1 \sim \left \{ \begin{array}{ccc} 
\text{Bernoulli}(\pi_1) & \mbox{if} & w_i = 0  \\
\text{Bernoulli}(\pi_0) & \mbox{if} & w_i = 1. 
\end{array}
\right. \label{eq:post_pred_indep}
\end{equation}

Based on \eqref{eq:post_pred_indep}, \cite{dingdasgupta2016} proposed the following procedure to impute missing outcomes under the assumption of independence of the potential outcomes.
\begin{procedure}[Imputation of missing binary outcomes in a two-arm randomized experiment assuming independence]
\leavevmode\par\nobreak
\label{proc:independent}
\begin{itemize}
    \item[Step-1:] Draw $(\widetilde{\pi}_0, \widetilde{\pi}_1)$ from \eqref{eq:LEAPposterior}, i.e., $\widetilde{\pi}_0 \sim \text{Beta}(n_{01} + \alpha_0, n_{00} + \beta_0)$, $\widetilde{\pi}_1 \sim \text{Beta}(n_{11} + \alpha_1, n_{10} + \beta_1)$.
    \item[Step-2:] Impute \emph{all} the missing outcomes using \eqref{eq:post_pred_indep} after substituting $(\widetilde{\pi}_0, \widetilde{\pi}_1)$ for $(\pi_0,\pi_1)$.
\end{itemize}
\end{procedure}

A single imputation based on the above two steps yields a value of $\tauFP$ and multiple imputations based on the above two steps yield the posterior distribution of $\tauFP$. \cite{dingdasgupta2016} showed that under the assumption of independence of potential outcomes, under mild conditions, the posterior mean of $\tauFP$ given the observed data is approximately equal to the difference between the observed means (or proportions) in the treated and control groups, well-known as the Neymanian point estimator of $\tauFP$. This result is summarized in the following Theorem.

\begin{theorem} [Theorem 2 in \cite{dingdasgupta2016}, Part 1] \label{thm:expected_ATE}
Assume that the prior pseudo-counts
$(\alpha_0,\beta_0,\alpha_1,\beta_1)$
are small compared to $n_{ij}$'s.
If the potential outcomes $Y_i(0)$ and $Y_i(1)$
are assumed to be independent, then the posterior mean of $\tauFP$ satisfies
\[
E(\tauFP \mid \mathbf{w}, \boldsymbol{y}^{\mathrm{obs}})
\approx \widehat{\tau},
\]

where $\widehat{\tau}=\frac{1}{N_1}\displaystyle\sum_{i=1}^N W_iY_i(1) - \frac{1}{N_0}\displaystyle\sum_{i=1}^N (1-W_i)Y_i(0)$, is the Neymanian point estimator of $\tauFP$ obtained from the observed outcomes. 
\end{theorem}

However, the assumption of independence of potential outcomes may not be plausible. If the potential outcomes are associated, Theorem \ref{thm:expected_ATE} may not hold and the Bayesian credible interval generated using this procedure may not have correct frequentist coverage probability. Keeping this caveat in mind, and noting that such association cannot be learned from the data, \cite{dingdasgupta2016} proposed a sensitivity analysis procedure which we will briefly summarize in the following section.

\subsection{Sensitivity analysis using parameter \texorpdfstring{$\gamma$}{gamma}}
\label{ss:gamma_sensitivity} 

Assuming that the joint distribution of $(Y_i(1), Y_i(0))$ is multinomial with parameters $\left( \pi_{11}, \pi_{10}, \pi_{01}, \pi_{00} \right)$ as shown in Table \ref{tab:2_by_2_multinomial}, \cite{dingdasgupta2016} defined the association parameter
\begin{equation}
\gamma = \frac{P\{Y(1) = 1 \mid Y(0) = 1\}}{P\{Y(1) = 1 \mid Y(0) = 0\}} = \frac{\pi_{11}}{\pi_{10}} \frac{1 - \pi_{0}}{\pi_{0}}, \label{eq:gamma}
\end{equation}
which lies in $(0, \infty)$. Clearly, under the assumption of independence of potential outcomes, $\gamma = 1$. The cell probabilities in Table \ref{tab:2_by_2_multinomial} can be equivalently characterized by the marginal probabilities $(\pi_1, \pi_0)$ and the parameter $\gamma$ as follows:
\begin{eqnarray}
\pi_{11} = \frac{\gamma \pi_{1} \pi_{0}}{1 - \pi_{0} + \gamma \pi_{0}}, &\quad& \pi_{10} = \frac{\pi_{1} (1 - \pi_{0})}{1 - \pi_{0} + \gamma \pi_{0}} \nonumber \\
\pi_{01} = \pi_{0} - \frac{\gamma \pi_{1} \pi_{0}}{1 - \pi_{0} + \gamma \pi_{0}}, &\quad& \pi_{00} = 1 - \pi_{0} - \pi_{1} + \pi_{11}. \label{eq:cell probabilities as function of gamma}
\end{eqnarray}

\begin{table}[ht]
\centering \caption{Multinomial model of the potential outcomes} \label{tab:2_by_2_multinomial}
    \begin{tabular}{l|cc|c} 
        \hline
        & $Y(0) = 1$ & $Y(0) = 0$ & Row sum \\ \hline
        $Y(1) = 1$ & $\pi_{11}$ & $\pi_{10}$ & $\pi_{1}$ \\
        $Y(1) = 0$ & $\pi_{01}$ & $\pi_{00}$ & $1 - \pi_{1}$ \\ \hline
        Column sum & $\pi_{0}$ & $1 - \pi_{0}$ & 1 \\
        \hline
    \end{tabular}
\end{table}

Under this model, the conditional distribution of missing outcomes $\ym_i$ given $\yo_i,w_i,\pi_0,\pi_1$ becomes
\begin{equation}
\yim| \yio, W_i=w_i, \pi_0, \pi_1 \sim \left \{ \begin{array}{ccc} 
\text{Bernoulli} \left(\frac{\pi_{11}}{\pi_0} \right) & \mbox{if} \ w_i = 0, \yio = 1  \\
\text{Bernoulli} \left(\frac{\pi_{10}}{1 - \pi_0}\right) & \mbox{if} \ w_i = 0, \yio = 0 \\ 
\text{Bernoulli} \left(\frac{\pi_{11}}{\pi_1} \right) & \mbox{if} \ w_i = 1, \yio = 1  \\
\text{Bernoulli} \left(\frac{\pi_{01}}{1 - \pi_1}\right) & \mbox{if} \ w_i = 1, \yio = 0
\end{array}
\right. \label{eq:post_pred_dep}
\end{equation}

Because the marginal probabilities $(\pi_0, \pi_1)$ have the same posterior distribution \eqref{eq:LEAPposterior}, a three-step imputation strategy proposed by \cite{dingdasgupta2016} for a chosen value of $\gamma^*$ of the association parameter $\gamma$ is summarized in Procedure \ref{proc:with_gamma}:
\begin{procedure}[Imputation of missing binary outcomes in a two-armed randomized experiment assuming that association parameter $\gamma$ in \eqref{eq:gamma} equals $\gamma^*$]
\leavevmode\par\nobreak
\label{proc:with_gamma}
\begin{itemize}
    \item[Step-1:] Draw $(\widetilde{\pi}_0, \widetilde{\pi}_1)$ from \eqref{eq:LEAPposterior}, i.e., $\widetilde{\pi}_0 \sim \text{Beta}(n_{01} + \alpha_0, n_{00} + \beta_0)$, $\widetilde{\pi}_1 \sim \text{Beta}(n_{11} + \alpha_1, n_{10} + \beta_1)$.
    \item[Step-2:] Obtain the cell probabilities $\left( \tilde{\pi}_{11}, \widetilde{\pi}_{10}, \widetilde{\pi}_{01}, \widetilde{\pi}_{00} \right)$ in Table \ref{tab:2_by_2_multinomial} by substituting $\pi_0 = \widetilde{\pi}_0$, $\pi_1 = \widetilde{\pi}_1$ and $\gamma = \gamma^*$ in \eqref{eq:cell probabilities as function of gamma}.
    \item[Step-3:] Impute \emph{all} the missing outcomes using \eqref{eq:post_pred_dep} after substituting $(\widetilde{\pi}_0, \widetilde{\pi}_1, \widetilde{\pi}_{11}, \widetilde{\pi}_{10}, \widetilde{\pi}_{01}, \widetilde{\pi}_{00} )$ for $(\pi_0, \pi_1, \pi_{11}, \pi_{10}, \pi_{01}, \pi_{00} )$.
\end{itemize}
\end{procedure}

As earlier, multiple imputations based on the above three steps yield the posterior distribution of $\tauFP$.

Although there is a one-to-one mapping between $(\gamma,\pi_0,\pi_1)$ and $(\pi_{11},\pi_{10},\pi_{01},\pi_{00})$, to ensure that the cell probabilities $(\pi_{11},\pi_{10},\pi_{01},\pi_{00})$ obtained from \eqref{eq:cell probabilities as function of gamma} lie in the interval $[0,1]$, the following conditions must be satisfied:
\begin{equation}
    \gamma(\pi_{1} - \pi_{0}) \leq 1 - \pi_{0}, \quad \gamma\pi_{0} \ge \pi_{1} + \pi_{0} - 1  \label{eq:gamma restrictions}
\end{equation}

In Step 2 of Procedure \ref{proc:with_gamma} described above, for certain chosen values of the
sensitivity parameter $\gamma$, one or more of the calculated joint
probabilities
$\left(\widetilde{\pi}_{11}, \widetilde{\pi}_{10},
\widetilde{\pi}_{01}, \widetilde{\pi}_{00}\right)$
may fall outside the admissible interval $[0,1]$.
In such cases, the corresponding posterior draw
$(\widetilde{\pi}_0,\widetilde{\pi}_1)$ must be rejected.
Consequently, the distribution of the retained draws is restricted
to the region satisfying the admissibility constraints imposed by
$\gamma$, which may differ from the posterior distribution of $(\pi_0,\pi_1)$ specified in
\eqref{eq:LEAPposterior}. This restriction may affect posterior inference for the average treatment effect (ATE) and lead to unexpected 
patterns in its point estimates as $\gamma$ varies, 
resulting in departures from the approximate agreement 
with the Neymanian estimator established under 
independence in Theorem 1, as illustrated by the 
following example. 

To illustrate this phenomenon, we consider an example from \cite{bissler2013everolimus} also used by \cite{dingdasgupta2016}, in which the authors compared the incidence of adverse events between a treatment group receiving everolimus and a control group.
Specifically, nasopharyngitis was reported in 19 of the 79
subjects in the treatment group and 12 of the 39 subjects
in the control group.
Thus, the observed data can be summarized by a $2 \times 2$
contingency table with cell counts
\[
(n_{11},n_{10},n_{01},n_{00})=(19,60,12,27).
\]

\begin{figure}[htbp]
    \centering
    \includegraphics[height=7.2cm]{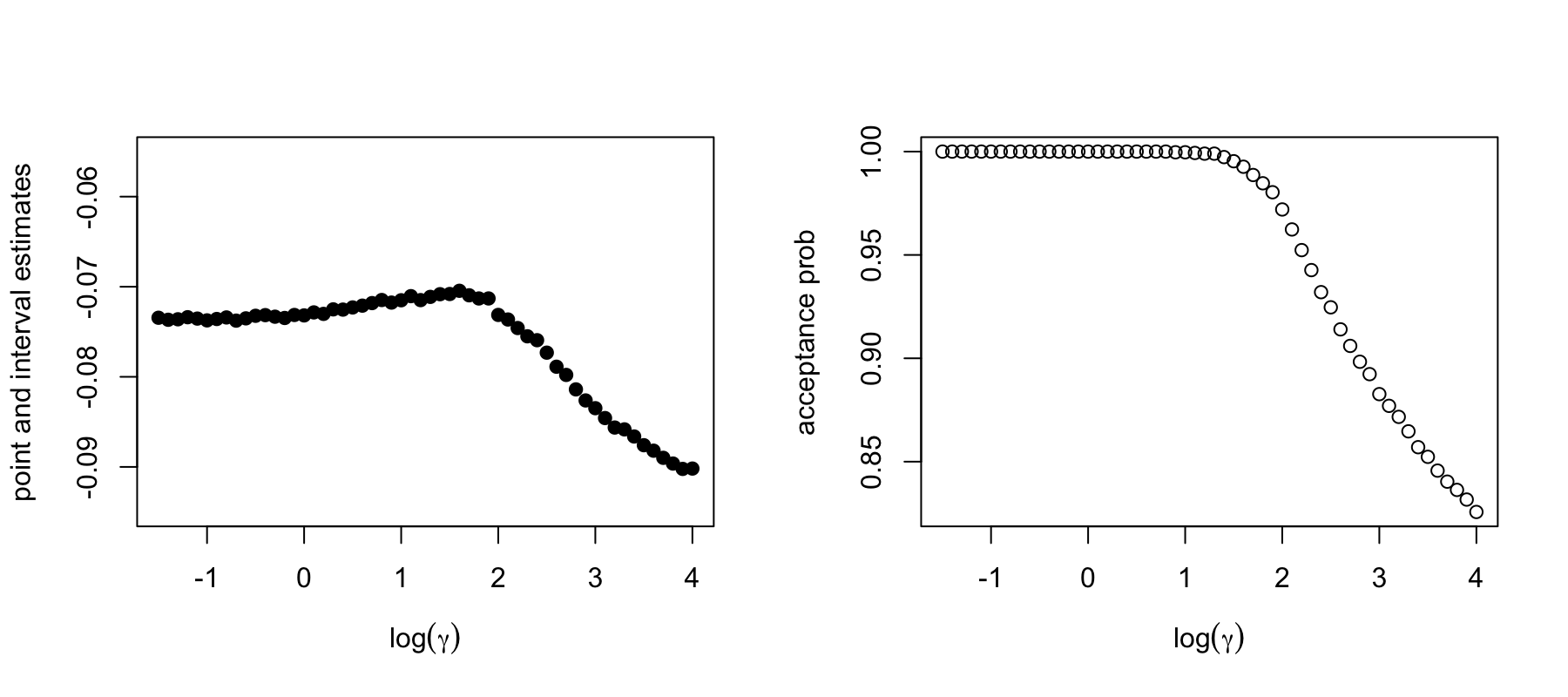}
    \caption{
    Sensitivity analysis of the average treatment effect (ATE)
    with respect to the sensitivity parameter $\gamma$ using
    the data from Bissler et al.\ (2013).
    \textbf{Left panel:} Posterior point estimates of the ATE
    (black points) for different
    values of $\log(\gamma)$.
    \textbf{Right panel:} Acceptance probability of posterior
    draws as a function of $\log(\gamma)$.
    }
    \label{fig:bissler_gamma_sensitivity}
\end{figure}

Figure~\ref{fig:bissler_gamma_sensitivity} illustrates the
effect of varying $\gamma$ on the posterior estimates of the
ATE and the probability of acceptance of posterior draws that satisfy \eqref{eq:gamma restrictions}.
As shown in the left panel, the point estimates of the ATE
remain relatively stable for smaller values of $\gamma$ but
exhibit a decreasing trend as $\gamma$ increases.
The right panel shows that the acceptance probability remains
close to one for smaller values of $\gamma$ and decreases
substantially for larger values.
This indicates that as $\gamma$ increases, a higher proportion
of posterior draws are rejected because the corresponding joint
probabilities do not satisfy the admissibility constraints.
Consequently, the retained posterior samples become increasingly
restricted, providing a plausible explanation for the observed decreasing
trend in the point estimate of the ATE.


\section{The Gaussian copula based model for binary outcomes} \label{sec:model copula}

To address the problem emerging from use of the sensitivity parameter $\gamma$ as discussed in Section \ref{ss:gamma_sensitivity}, we introduce the correlation parameter in Gaussian copula based model \citep{nelsen2006copulas,joe2014dependence} for the binary potential outcomes as our proposed sensitivity parameter. Assume the same model for potential outcomes described in Section \ref{ss:binary model}, with the marginal distributions of $Y_i(0)$ and $Y_i(1)$ being Bernoulli($\pi_0$) and Bernoulli($\pi_1$) respectively, yielding the same likelihood function as \eqref{likelihood potential outcomes}, and the same posterior distribution of the parameters $\bm{\theta}=(\pi_0,\pi_1)$ as \eqref{eq:LEAPposterior}. The joint distribution of $(Y_i(1), Y_i(0))$ is multinomial with parameters $\left( \pi_{11}, \pi_{10}, \pi_{01}, \pi_{00} \right)$ as shown in Table \ref{tab:2_by_2_multinomial}.

Now, we assume that there is a latent vector $\mathbf{r}=(r_0, r_1)^\top \sim N\left(\bm{0}, \begin{pmatrix} 1 & \rho \\ \rho & 1 \end{pmatrix}\right)$, which generates the  potential outcomes as follows\\
 For $j=0,1$:
\begin{equation}
    Y(j) = 
    \begin{cases} 
    1 & \text{if } \Phi(r_j) < \pi_j \\
    0 & \text{otherwise}
    \end{cases} \label{eq:Y_copula}        
\end{equation}
where $\Phi$ is the CDF of a standard normal distribution. The correlation parameter $\rho$ is our proposed sensitivity parameter. Note that \(\rho\) represents the correlation between the underlying latent Gaussian variables rather than the correlation between the binary potential outcomes themselves. Under this generative model, the conditional distribution of $\ym_i$ given $\yo_i,w_i,\pi_0,\pi_1$ remains the same as in \eqref{eq:post_pred_dep}, but now the cell probabilities  $(\pi_{11},\pi_{10},\pi_{01},\pi_{00})$ in Table \ref{tab:2_by_2_multinomial} are functions of $\pi_0,\pi_1$ and $\rho$ instead of ($\pi_0,\pi_1$, $\gamma$) as in \eqref{eq:cell probabilities as function of gamma}. Recall that the marginal probabilities of success are:
\[
    \pi_1 = P(Y(1)=1); \hspace{1cm} \pi_0 = P(Y(0)=1)
\]
The corresponding latent normal thresholds are derived using the inverse standard normal CDF, $\Phi^{-1}(\cdot)$:
\[
    c_1 = \Phi^{-1}(\pi_1); \hspace{1cm} c_0 = \Phi^{-1}(\pi_0)
\]
Using the underlying structure in \eqref{eq:Y_copula}, we propose the
following imputation procedure, in which the missing
potential outcomes are imputed under the Gaussian copula
model for a specified value of the sensitivity parameter
$\rho$, with the marginal outcome probabilities determined
by $(\tilde{\pi}_0,\tilde{\pi}_1)$.


\begin{procedure}[Imputation of missing binary outcomes in a two-armed randomized experiment assuming that the sensitivity parameter is $\rho$]
\leavevmode\par\nobreak
\label{proc:copula for K=1}

\begin{itemize}
    \item[Step-1:] Draw
    $(\widetilde{\pi}_0,\widetilde{\pi}_1)$
    from \eqref{eq:LEAPposterior}, i.e.,
    $\widetilde{\pi}_0 \sim
    \text{Beta}(n_{01}+\alpha_0,n_{00}+\beta_0)$
    and
    $\widetilde{\pi}_1 \sim
    \text{Beta}(n_{11}+\alpha_1,n_{10}+\beta_1)$.

    \item[] \textbf{For each unit
    $i=1,\ldots,N$, perform Steps 2--3:}

    \item[Step-2:] Generate the latent random vector
    $\bm{r}_i=(r_{i0},r_{i1})^\top$ where
    \[
    \bm{r}_i \sim \mathcal{N}_2
    \left(
    \begin{pmatrix} 0 \\ 0 \end{pmatrix},
    \begin{pmatrix}
    1 & \rho \\
    \rho & 1
    \end{pmatrix}
    \right),
    \]
    where $\rho\in(-1,1)$ is the sensitivity parameter controlling the dependence
    between $r_{i0}$ and $r_{i1}$.

    \item[Step-3:] Based on the observed treatment assignment
    $w_i$ and observed outcome $y_i^{\mathrm{obs}}$, accept/reject the draw $\mathbf{r}_i$ subject to the stated condition and if accepted, impute the missing outcomes as follows:

    \begin{itemize}

        \item[]\textbf{Case 1:}
        If $w_i=1$ and $\yio=1$,
        accept $\bm{r}_i$ if
        $\Phi(r_{i1})<\widetilde{\pi}_1$.
        Upon acceptance, impute
        \[
        \yim=
        \begin{cases}
        1, & \Phi(r_{i0})<\widetilde{\pi}_0,\\
        0, & \text{otherwise}.
        \end{cases}
        \]

        \item[]\textbf{Case 2:}
        If $w_i=1$ and $\yio=0$,
        accept $\bm{r}_i$ if
        $\Phi(r_{i1})>\widetilde{\pi}_1$.
        Upon acceptance, impute
        \[
        \yim=
        \begin{cases}
        1, & \Phi(r_{i0})<\widetilde{\pi}_0,\\
        0, & \text{otherwise}.
        \end{cases}
        \]

        \item[]\textbf{Case 3:}
        If $w_i=0$ and $\yio=1$,
        accept $\bm{r}_i$ if
        $\Phi(r_{i0})<\widetilde{\pi}_0$.
        Upon acceptance, impute
        \[
        \yim=
        \begin{cases}
        1, & \Phi(r_{i1})<\widetilde{\pi}_1,\\
        0, & \text{otherwise}.
        \end{cases}
        \]

        \item[]\textbf{Case 4:}
        If $w_i=0$ and $\yio=0$,
        accept $\bm{r}_i$ if
        $\Phi(r_{i0})>\widetilde{\pi}_0$.
        Upon acceptance, impute
        \[
        \yim=
        \begin{cases}
        1, & \Phi(r_{i1})<\widetilde{\pi}_1,\\
        0, & \text{otherwise}.
        \end{cases}
        \]
    \end{itemize}    
        \item[]\textbf{Rejection rule:}
    If the acceptance condition in the applicable
    case is not satisfied, discard $\bm{r}_i$
    and return to Step 2 for the same unit.
    Otherwise, proceed to the next unit.
\end{itemize}

\end{procedure}
Unlike Procedure \ref{proc:with_gamma}, in which inadmissible joint probabilities necessitate rejection of the corresponding posterior draws of the marginal parameters, the rejection mechanism in Procedure \ref{proc:copula for K=1} operates exclusively on the latent Gaussian vectors. Consequently, the posterior draws of the marginal parameters remain unaffected by the choice of the sensitivity parameter.
\begin{figure}[htbp]
    \centering
    \includegraphics[height=7.5cm]{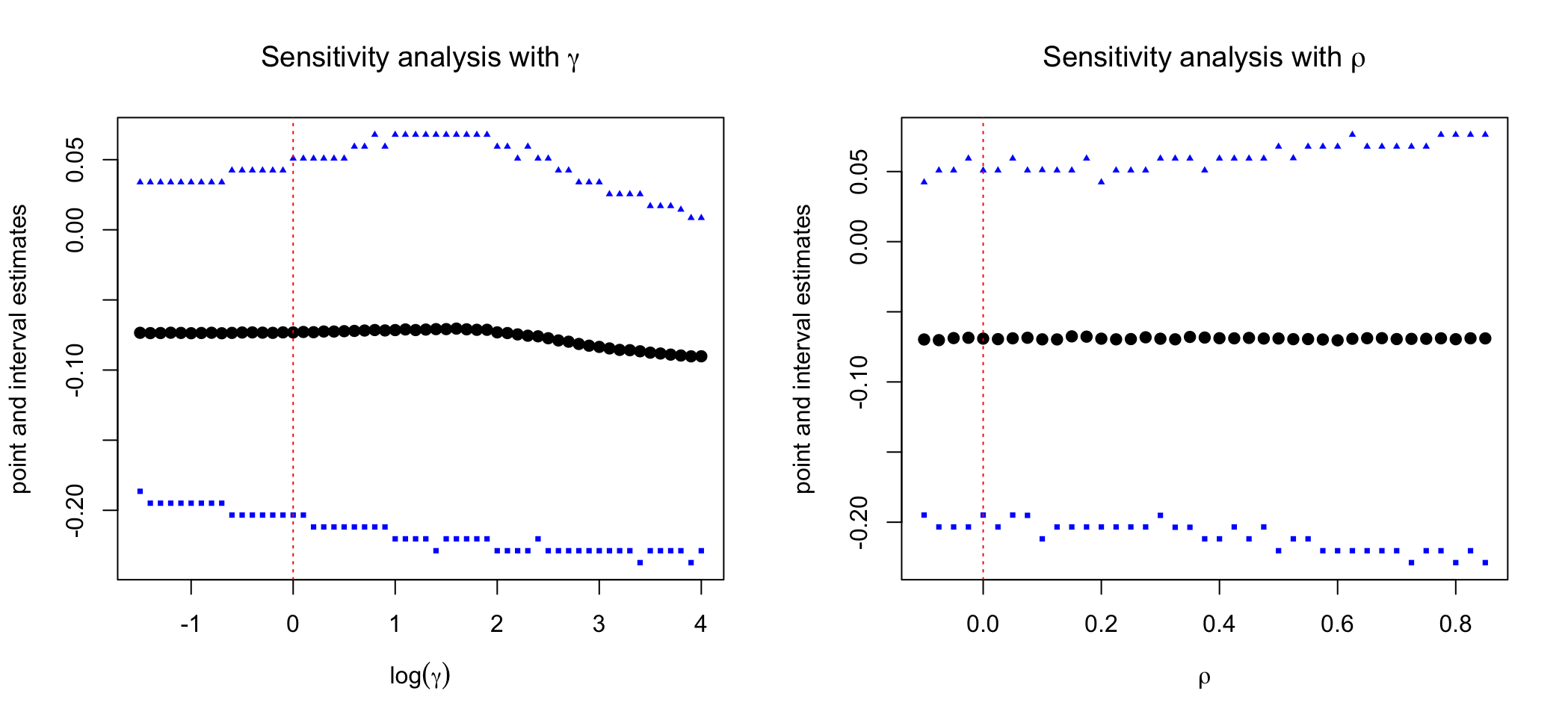}
    \caption{
    Sensitivity analysis of the average treatment effect (ATE)
    with respect to the sensitivity parameters $\gamma$ and $\rho$ using
    the data from Bissler et al.\ (2013).
    \textbf{Left panel:} Posterior point estimates of the ATE
    (black points) and the corresponding lower and upper bounds
    of the $95\%$ credible intervals (blue points) for different
    values of $\log(\gamma)$.
    \textbf{Right panel:} Posterior point estimates of the ATE
    (black points) and the corresponding lower and upper bounds
    of the $95\%$ credible intervals (blue points) for different
    values of $\rho$.
    }
    \label{fig:bissler_sensitivity_gamma_vs_rho}
\end{figure}

The right panel of Figure \ref{fig:bissler_sensitivity_gamma_vs_rho} illustrates the sensitivity analysis on the posterior inference for $\tauFP$ using the proposed procedure based on sensitivity parameter $\rho$ and compares it with the existing procedure based on sensitivity parameter $\gamma$ (left panel). As seen from Figure \ref{fig:bissler_sensitivity_gamma_vs_rho} the proposed procedure is able to keep the point estimates of $\tauFP$ stable over the entire range of the sensitivity parameter $\rho$. We will now state a Theorem that explains this stability by showing that under mild assumptions, the posterior expectation of $\tauFP$ under the Gaussian copula model is approximately equal to its Neymanian estimator $\widehat{\tau}$ for sufficiently large $N$ over the entire range of the correlation parameter $\rho$. First, we state a lemma that is interesting in its own right, while forming the basis for the proof of Theorem \ref{thm:expected_ATE_copula}.

\begin{lemma} \label{lem:expected_ATE_copula}
Let $\mathcal D=(\mathbf Y^{\mathrm{obs}},\mathbf W)$
denote the observed data from a completely randomized
experiment with binary potential outcomes summarized in Table \ref{tab:2-by-2}. Suppose, for $i=1, \ldots, N$, the potential outcomes $(Y_i(0), Y_i(1))$ follow the Gaussian copula model \eqref{eq:Y_copula}, where the latent vectors $(r_{i0}, r_{i1})^{\T}$ are independent across units.

Define
\begin{eqnarray}
\pi_{11}(\pi_0,\pi_1,\rho)
&=\Phi_2\left(
\Phi^{-1}(\pi_0),
\Phi^{-1}(\pi_1);\rho
\right), \label{eq:pi_11} \\
\Delta_\rho(\pi_0,\pi_1)
&=\pi_{11}(\pi_0,\pi_1,\rho)-\pi_0\pi_1, \label{eq:delta_rho}
\end{eqnarray}
where $\Phi_2(\cdot, \cdot)$ denotes the standard bivariate normal
CDF with correlation parameter $\rho$.

Then, the conditional posterior expectation of the
finite-population average treatment effect
$\tau^{\mathrm{FP}}$ is
\begin{equation}
\begin{aligned}
&\mathbb E[
\tau^{\mathrm{FP}}\mid
\mathcal D,\pi_0,\pi_1,\rho]\\
&=
\frac{n_{11}-n_{01}+N_0\pi_1-N_1\pi_0}{N} +
\frac{\Delta_\rho(\pi_0,\pi_1)}{N}
\left[
\frac{n_{01}-N_0\pi_0}{\pi_0(1-\pi_0)}
-
\frac{n_{11}-N_1\pi_1}{\pi_1(1-\pi_1)}
\right].
\end{aligned}
\label{eq:expected_ATE_copula}
\end{equation}
\end{lemma}

Lemma \ref{lem:expected_ATE_copula} provides a result on the posterior expectation of the finite population ATE conditional on the latent association parameter $\rho$ and the marginal probabilities $\pi_0$ and $\pi_1$. The dependence of this expectation on $\rho$ is captured through the term $\Delta_\rho(\pi_0,\pi_1)$, which reduces to zero under independence of potential outcomes, i.e., for $\rho=0$, for all $\pi_0, \pi_1$. This observation leads to the following corollary, which re-establishes Theorem \ref{thm:expected_ATE} as a special case if independence holds in the Gaussian copula model.

\begin{corollary} \label{cor:copula_indep}
Assume that the prior pseudo-counts $(\alpha_0,\beta_0,\alpha_1,\beta_1)$
are small compared to $n_{ij}$'s. If the latent correlation parameter $\rho$ is zero, the posterior mean of $\tauFP$ conditional on the observed data is:
\[
E(\tau^{\mathrm{FP}} \mid \mathcal{D}, \rho=0)
\approx \widehat{\tau},
\]
where $\widehat{\tau} = \widehat p_1-\widehat p_0$ is the Neymanian estimator of $\tauFP$.
\end{corollary}

Lemma \ref{lem:expected_ATE_copula} also leads to another corollary (Corollary \ref{cor:ATE_Neyman}), which follows by substituting $\pi_0=\widehat p_0=n_{01}/N_0$ and
$\pi_1=\widehat p_1=n_{11}/N_1$ into \eqref{eq:expected_ATE_copula}, making the expression within square brackets in the second term vanish and again yielding the Neymanian estimator $\widehat{\tau}$.

\begin{corollary} \label{cor:ATE_Neyman}
Suppose all four observed cell counts are positive. Then
\[
\mathbb E[
\tau^{\mathrm{FP}} \mid
\mathcal D, \pi_0 = \widehat p_0,\pi_1 = \widehat p_1,\rho]
=
\widehat{\tau}
\]
for every $\rho \in (-1,1)$.
\end{corollary}

Finally, we state the Theorem that generalizes Corollary \ref{cor:copula_indep} to the entire range of the correlation parameter $\rho$, explaining its stability.

\begin{theorem} \label{thm:expected_ATE_copula}
Suppose $\pi_0$ and $\pi_1$ have independent $\operatorname{Beta}(\alpha_j,\beta_j)$ priors with fixed positive hyperparameters,
all four observed cell counts are positive, and $N_0/N$ and $N_1/N$ are bounded away from zero.
Then
\begin{equation}
    \mathbb E[\tau^{\mathrm{FP}}\mid\mathcal D,\rho]=\widehat{\tau}+O(N^{-1}),
\label{eq:assymtotic deviation of ATE_copula from tau hat}
\end{equation}
uniformly over $\rho\in(-1,1)$.
\end{theorem}

\section{Extension to \texorpdfstring{$2^K$}{2K} factorial designs} \label{sec:factorial}

First, we introduce some key definitions and notation from \cite{dasguptarubin2026}. Consider a $2^K$ experiment with $N$ units, in which the levels of each of the $K$ factors are denoted by 0 and 1. Let the treatment combinations be arranged lexicographically starting with $(0 \ 0 \ \ldots \ 0)$ and ending with $(1 \ 1 \ \ldots \ 1)$. Thus, for example, in a $2^3$ experiment, the eight treatment combinations starting with $(0 \ 0 \ 0)$ and ending with $(1 \ 1  \ 1)$ as shown in Table \ref{tab:tr_comb} are numbered as $j = 1, 2, \ldots, 8$, respectively.

\begin{table}[ht]
\centering  \small
\caption{Treatment combinations in a $2^3$ experiment} \label{tab:tr_comb}
\begin{tabular}{c|cccccccc}
Treatment number ($j$)  & 1 & 2 & 3 & 4 & 5 & 6 & 7 & 8 \\ \hline
Level combination & 000 & 001 & 010 & 011 & 100 & 101 & 110 & 111 \\ \hline
\end{tabular}
\end{table}

For $i = 1, \ldots, N$, under the Stable Unit Treatment Value Assumption or SUTVA \citep{rubin1980}, the $i$th unit has $J = 2^K$ potential outcomes, $Y_i(1), \ldots, Y_i(J)$, corresponding to the $J$ treatment combinations (see Table \ref{tab:PO}). Let $\mathbf{Y}_i$ denote the $J \times 1$ vector of binary potential outcomes for unit $i$.  For unit $i$, the unit-level main effect of factor $k\in\{1, \ldots, K\}$ is defined as the difference between the averages of potential outcomes for unit $i$ for which the levels of factor $k$ are at levels 1 versus 0.

Notationally, we can express the unit-level main effect of factor $k$ as $\tau_{i,k} = 2^{-(K-1)}\bm{\lambda}_k^{\T} \mathbf{Y}_i$, where $\bm{\lambda}_k$ is a contrast vector (i.e., a vector whose elements sum to 0 but are not all zero) with elements 1 and -1, corresponding to the treatment combinations containing levels 1 and 0 of factor $k$ respectively.

Proceeding along the lines of \cite{DPR2015}, interactions can be defined as contrasts of the form $2^{-(K-1)} {\bm \lambda}^{\T} \mathbf{Y}_i$, where the contrast vector ${\bm \lambda}$ for any interaction (two-factor or higher) can be derived by element-wise multiplication of the contrast vectors of the corresponding main effects, for factors involved in the interaction. In addition to interactions, it is useful to define the average of all potential outcomes as $\tau_{i,0} = 2^{-K} {\bm \lambda}_0^{\T} \mathbf{Y_i} $, where ${\bm \lambda}_0$ is a $J$-dimensional vector of ones.

Thus, for a $2^K$ factorial design, for each unit we can define $2^K-1 = J-1$ factorial effects comprising $\genfrac{(}{)}{0pt}{}{K}{1}$ main effects, $\genfrac{(}{)}{0pt}{}{K}{2}$ 2-factor interactions, $\genfrac{(}{)}{0pt}{}{K}{3}$ 3-factor interactions, $\ldots$, $\genfrac{(}{)}{0pt}{}{K}{K}$ $K$-factor interaction. Denoting these $J-1$ unit-level factorial effects (shown in columns 6-12 of Table \ref{tab:PO} for a $2^3$ design) by $\tau_{i \ell}$, $i=1, \ldots, N$ and $\ell = 1, \ldots, J-1$, where $\ell$ is an index over all $J-1$ factorial effects, we can collect all factorial effects and the average into a $J \times 1$ vector $\bm{\tau}_i = (2\tau_{i,0}, \tau_{i,1}, \ldots, \tau_{i,J-1})^{\T}$. 

Noting that for $\ell = 1, \ldots, J-1$, $\tau_{i, \ell} = 2^{-(K-1)}\bm{\lambda}_{\ell}^{\T} \mathbf{Y}_i$, where $\bm{\lambda}_{\ell}$ is the contrast vector corresponding to the $\ell$th factorial effect, an easy representation of the vector of unit-level factorial effects in terms of potential outcomes is
\begin{equation}
\bm{\tau}_i = \frac{1}{2^{K-1}} \mathbf{L}^{\T} \mathbf{Y}_i, \label{eq:unit-level}
\end{equation}
where $\mathbf{L} = \left( {\bm \lambda}_0, {\bm \lambda}_1, \ldots, {\bm \lambda}_{J-1} \right)$ is a $J \times J$ matrix with mutually orthogonal columns satisfying $\mathbf{L} \mathbf{L}^{\T} = \mathbf{L}^{\T} \mathbf{L} = 2^K \mathbf{I}_{J}$, where $\mathbf{I}_J$ denotes the identity matrix of order $J$.

The finite-population level counterpart of each unit-level factorial effect $\tau_{i, \ell}$ can be defined by averaging these unit-level effects over the $N$ units, alternatively expressed as a contrast of the average potential outcomes for the $J$ treatment effects $\left( \overline{Y}(1), \ldots, \overline{Y}(J) \right)$ shown in columns 2-5 of the penultimate row of Table \ref{tab:PO} for a $2^3$ experiment. Because the potential outcomes are binary, $\overline{Y}(j)$ actually represents the population proportion $P_j$ of ones. Thus, we can express the finite population factorial effects $\tau_{\ell}$ shown in columns 6-12 of the penultimate row of Table \ref{tab:PO} as:
\begin{equation}
\tau_{\ell} = N^{-1} \sum_{i=1}^N \tau_{i, \ell} =  \frac{1}{2^{K-1}}\bm{\lambda}_{\ell}^{\T} \overline{\mathbf{Y}} =  \frac{1}{2^{K-1}}\bm{\lambda}_{\ell}^{\T} {\mathbf{P}}, \label{eq:finitepop}
\end{equation}
where $\overline{\mathbf{Y}} = \left( \overline{Y}(1), \ldots, \overline{Y}(J) \right) \equiv \mathbf{P} = (P_1, \ldots, P_J)^{\T}$ is the vector of the average proportion of ones for each treatment combination.

Let $\tauFP = N^{-1} \sum_{i=1}^N \bm{\tau}_i = (2\tau_{0}, \tau_{1}, \ldots, \tau_{J-1})^{\T}$ denote the vector of all finite-population factorial effects including the mean $\tau_0$. Then, from \eqref{eq:unit-level} and \eqref{eq:finitepop} we have
\begin{equation}
\tauFP = \frac{1}{2^{K-1}} \mathbf{L}^{\T} \overline{\mathbf{Y}} =  \frac{1}{2^{K-1}}  \mathbf{L}^{\T} {\mathbf{P}}. \label{eq:tauFP}
\end{equation} 

\begin{table} [htbp]
\centering \footnotesize
\caption{Potential outcomes and estimands in a $2^3$ experiment. The main effects of factors 1,2,3 are indexed by 1, 2 and 3 respectively, the two-factor interactions 12, 13, 23 are indexed by 4,5,6 respectively and the three-factor interaction is indexed by 7.} \label{tab:PO}
\renewcommand\arraystretch{1.15}
\begin{tabular} {c|c|c|c|c|c|c|c|c|c|c|c} \hline
 Unit      & \multicolumn{4}{c|}{Level Combinations} & \multicolumn{7}{c}{Factorial effect}  \\
($i$) & 1: $000$ & 2: $001$ & $\cdots$ & 8: $111$ & 1 & 2 & 3 & 4 & 5 & 6 & 7 \\ \hline
1              &  $Y_1(1)$     &   $Y_1(2)$  &  $\cdots$ & $Y_1(8)$  & $\tau_{1,1}$ & $\tau_{1,2}$ & $\tau_{1,3}$ & $\tau_{1,4}$ & $\tau_{1,5}$ & $\tau_{1,6}$ & $\tau_{1,7}$ \\
$\vdots$   &  $\vdots$     &   $\vdots$  &  $\vdots$ &  $\vdots$ & $\vdots$ & $\vdots$  & $\vdots$  & $\vdots$ & $\vdots$ & $\vdots$ & $\vdots$ \\
$N$            & $Y_{N}(1)$     &   $Y_{N}(2)$  &  $\cdots$ & $Y_{N}(8)$ & $\tau_{N,1}$ & $\tau_{N,2}$ & $\tau_{N,3}$  & $\tau_{N,4}$ & $\tau_{N,5}$ & $\tau_{N,6}$ & $\tau_{N,7}$\\
\hline \hline
Average & $\overline{Y}(1)$ & $\overline{Y}(2)$ &  $\cdots$ & $\overline{Y}(8)$ & $\tau_1$ &  $\tau_2$ & $\tau_3$ & $\tau_4$ & $\tau_5$ & $\tau_6$ & $\tau_7$ \\ 
            & $=P_1$ & $=P_2$ &  $\cdots$ &  $=P_{8}$ & & & & & & & \\ \hline \hline 
Variance & $S_1^2$ & $S_2^2$  & $\cdots$ & $S^2_8$ & $S^2_{\tau_1}$ & $S^2_{\tau_2}$ & $S^2_{\tau_3}$ & $S^2_{\tau_4}$ & $S^2_{\tau_5}$ & $S^2_{\tau_6}$ & $S^2_{\tau_7}$ \\ \hline
\end{tabular}
\end{table}

\subsection{The Bayesian framework for binary outcomes in a \texorpdfstring{$2^K$}{2K} experiment} \label{ss:Bayes_2K}
\label{2k modeling}
As in the case of $K=1$, we first consider a model with independent potential outcomes, and then introduce a sensitivity analysis to examine how deviations from this independence assumption influence our Bayesian inferences.

As in the case of $K=1$ discussed in section \ref{ss:binary model}, here we assume that conditional on parameters  $\bm{\theta}=(\pi_1$,$\pi_2$,$\cdots$,$\pi_{J})$ the binary potential outcomes $Y_i(1),Y_i(2),\cdots,Y_i(J)$ are distributed marginally as Bernoulli random variables with parameters $\pi_1$,$\pi_2$,$\cdots$,$\pi_{J}$, where $J=2^K$. The parameters $\pi_j$'s are assumed to follow independent Beta prior distributions with hyperparameters $(\alpha_j, \beta_j)$'s. The likelihood function of the parameters given the observed data $(\yo,\mathbf{w})$ is a straightforward extension of \eqref{likelihood potential outcomes}:
\begin{eqnarray}
\pr(\yo, \mathbf{w} | \theta) 
    &\propto& \prod_{j=1}^{J}\prod_{i:w_i=j} \pi_j^{\yio} (1- \pi_j)^{1- \yio} \nonumber \\
    &=& \prod_{j=1}^{J}\pi_j^{n_{j1}} (1-\pi_j)^{n_{j0}},
\label{2k likelihood potential outcomes}
\end{eqnarray}
where ${n_{j1}}$ and ${n_{j0}}$s are the summary counts in a $J\times2$ representation of the binary data shown in Table \ref{tab:summary factorial_outcomes}.

\begin{table}[H]
\centering
\caption{$J \times 2$ table of observed binary outcomes ($J = 2^K$)}
\label{tab:summary factorial_outcomes}
\small
\begin{tabular}{|c|c|c|c|}
\hline
 & $y = 1$ & $y = 0$ & Total \\ \hline
$W = 1$ & $n_{11}$ & $n_{10}$ & $N_1$ \\ \hline
$W = 2$ & $n_{21}$ & $n_{20}$ & $N_2$ \\ \hline
$\vdots$ & $\vdots$ & $\vdots$ & $\vdots$ \\ \hline
$W = J$ & $n_{J1}$ & $n_{J0}$ & $N_J$ \\ \hline
Total & $n_{+1}$ & $n_{+0}$ & $N$ \\ \hline
\end{tabular}
\end{table}

Then, the posterior distribution of $\bm\theta=(\pi_1,\pi_2,\cdots,\pi_{J})$ becomes
\begin{eqnarray}
&& \pr(\pi_1,\cdots \pi_J | \yo, \mathbf{w}) 
\propto \prod_{j=1}^J\pi_j^{n_{j1} + \alpha_j - 1} (1-\pi_j)^{n_{j0} + \beta_j - 1} \label{eq:2Kposterior}
\end{eqnarray}

i.e., conditional on $(\yo,\mathbf{w})$, $\pi_j \sim \text{Beta}(n_{j1} + \alpha_j, n_{j0} + \beta_j)$ for $j=1,\cdots,J$ and $\pi_1,\cdots,\pi_J$ are independent aposteriori. If the potential outcomes are assumed independent, the distribution of missing outcomes conditioned on the observed outcomes and marginal probability parameters is 
\begin{equation}
\yim(j)| \yio, W_i=w, \pi_1,\cdots \pi_J \sim  
\text{Bernoulli}(\pi_j)  \hspace{1cm}\text{for } j\ne w, j=1,2,\cdots,J; w=1,\cdots,J 
\label{eq:2Kpost_pred_indep}
\end{equation}
where $\yim(j)$ is the missing potential outcome $Y_i(j)$ in the $(J-1)$ dimensional vector of missing outcomes.

Similar to section \ref{ss:binary model}, the procedure for imputing missing outcomes under the assumption of independence of potential outcomes can be summarized in Procedure 4
\begin{procedure}[Imputation of missing binary outcomes in a $2^K$ factorial experiment assuming independence of potential outcomes]
    \leavevmode\par\nobreak
    \label{proc:ind general k}
    \begin{itemize}
        \item[Step-1:] Draw $(\widetilde{\pi}_1,\cdots\widetilde{\pi}_J)$ from \eqref{eq:2Kposterior}, i.e., $\pi_j \sim \text{Beta}(n_{j1} + \alpha_j, n_{j0} + \beta_j)$ for $j=1,2,\cdots,J$.
        \item[Step-2:] Impute \emph{all} the missing outcomes using \eqref{eq:2Kpost_pred_indep} after substituting $(\widetilde{\pi}_1,\cdots\widetilde{\pi}_J)$ for $(\pi_1,\cdots\pi_J)$.
    \end{itemize}
\end{procedure}

A single imputation made this way would lead to generation of an imputed vector $\mathbf{P}$ of average proportions and one realization of $\tauFP$ from \eqref{eq:tauFP}, and multiple imputations will yield the posterior distribution of $\tauFP$.

\subsection{Dependent potential outcomes and sensitivity analysis} \label{ss:factorial_sensitivity}
We now extend our copula based model to capture the dependence structure among the potential outcomes to the general case of $K\ge 2$. Assume the same model for potential outcomes as in Section \ref{2k modeling}, yielding the same likelihood function as in \eqref{2k likelihood potential outcomes} and the same posterior distribution as in \eqref{eq:2Kposterior}. 

To model the association among the potential outcomes, we assume that there is a latent vector of dimension $J$, 
$\bm r=(r_1,r_2,\cdots,r_J)^\top\sim N\left(0,\Sigma\right)$, that generates the potential outcomes $Y(j)$ for $j=1,2,\cdots,J$ by \eqref{eq:Y_copula}. We assume that the variance parameters (diagonal elements of $\Sigma$) are one. The set of $\binom{J}{2}$ correlation parameters, i.e, the off-diagonal elements of $\Sigma$ constitute sensitivity parameters. The imputation procedure based on this model is a straightforward extension of Procedure \ref{proc:copula for K=1}. When $\Sigma=I_J$, the identity matrix of order $J$, 
the potential outcomes within each unit are conditionally 
independent given $\bm{\theta}$.

\begin{procedure}[Imputation of missing binary outcomes in a $2^K$ factorial experiment assuming that the sensitivity matrix is $\Sigma$]
\leavevmode\par\nobreak
\label{proc:copula general k}

\begin{itemize}

    \item[Step-1:] Draw
    $(\widetilde{\pi}_1,\ldots,\widetilde{\pi}_J)$
    from \eqref{eq:2Kposterior}, i.e., $\widetilde{\pi}_j \sim
    \text{Beta}(n_{j1}+\alpha_j,n_{j0}+\beta_j),
    \quad j=1,\ldots,J$,
    where $J=2^K$.

    \item[] \textbf{For each unit
    $i=1,\ldots,N$, perform Steps 2--3:}

    \item[Step-2:] Generate the latent random vector
    $\bm{r}_i=(r_{i1},\ldots,r_{iJ})^\top \sim
    \mathcal{N}_J
    \left(\bm{0},\Sigma_{\bm{\rho}}\right)$ ,
    where $\Sigma_{\bm{\rho}}$ is a positive
    definite correlation matrix, and the set of correlation parameters
    denotes the sensitivity parameters.

    \item[Step-3:] Suppose unit $i$ receives
    treatment combination $W_i=w$, where
    $w\in\{1,\ldots,J\}$. Based on the observed treatment assignment
    $w_i$ and observed outcome $y_i^{\mathrm{obs}}$, accept/reject the draw $\mathbf{r}_i$ subject to the stated condition and if accepted, impute the missing outcomes as follows:

    \begin{itemize}
        \item[]\textbf{Case 1:}
        If $y_i^{\mathrm{obs}}=1$,
        accept $\bm{r}_i$ if
        $\Phi(r_{iw})<\widetilde{\pi}_w$.
        Upon acceptance, impute the outcome corresponding to treatment $j$ in the vector of missing outcomes:
        \[
        \yim(j)=
        \begin{cases}
        1, & \Phi(r_{ij})<\widetilde{\pi}_{j},\\
        0, & \text{otherwise},
        \end{cases}
        j = 1, \ldots, J, \quad j\neq w.
        \]

        \item[]\textbf{Case 2:}
        If $y_i^{\mathrm{obs}}=0$,
        accept $\bm{r}_i$ if
        $\Phi(r_{iw})>\widetilde{\pi}_w$.
        Upon acceptance, impute the outcome corresponding to treatment $j$ in the vector of missing outcomes:
        \[
        \yim(j)=
        \begin{cases}
        1, & \Phi(r_{ij})<\widetilde{\pi}_{j},\\
        0, & \text{otherwise},
        \end{cases}
        j = 1, \ldots, J, \quad j\neq w.
        \]
        \item[]
 \end{itemize}        
\textbf{Rejection rule:} If the acceptance condition in the applicable case is not satisfied, discard $\bm{r}_i$ and return to Step 2 for the same unit.
Otherwise, proceed to the next unit.

\end{itemize}
\end{procedure}

\subsection{Varying the sensitivity matrix}
\label{varying sensitivity matrix}

We have proposed an imputation method based on a Gaussian copula model, wherein the sensitivity parameters comprise the $\binom{J}{2}$ off-diagonal elements of the correlation matrix $\Sigma$, with $J=2^K$. To conduct a comprehensive sensitivity analysis, it is necessary to vary these parameters systematically. In the single-factor case ($K=1$), the model reduces to a single sensitivity parameter $\rho$, as described in Section \ref{sec:model copula}. By constraining the diagonal elements of $\Sigma$ to 1, the off-diagonal elements are interpreted as correlation parameters rather than covariances. Analogous to the one-dimensional setting, we aim to explore the entire admissible parameter space for the full correlation matrix $\Sigma$. To achieve this goal, we adopt a space-filling strategy (\cite{santner2003design}) that allows us to systematically explore valid correlation matrices and assess how different dependence structures influence inference for factorial effects.

For the space-filling exploration of general and Hamming-distance-based correlation structures, we primarily restrict attention to nonnegative correlations, as strong negative associations among potential outcomes of the same individual may be less plausible in many applications. Let the set of sensitivity parameters be denoted by the vector $\bm{\rho}=(\rho_1,\rho_2,\cdots,\rho_D)$, such that $\bm{\rho} \in (0,1)^D$, where $D={\binom{J}{2}}$. A fundamental constraint on any candidate vector $\bm{\rho}'\in (0,1)^D$ is that the corresponding matrix $\Sigma_{\bm{\rho}'}$ must be strictly positive definite to guarantee a valid correlation matrix. This constraint can be accommodated by incorporating a straightforward acceptance-rejection sampling procedure into the space-filling design algorithm.

\begin{procedure}[Generating a Space-filling set of combinations of correlation parameters that yields a positive definite correlation matrix] \label{proc:space-filling}
\leavevmode\par\nobreak
\label{Space filling method} 
    \begin{itemize}
    \item[Step 1:] Draw a sample of candidate vectors $\bm{\rho}^{\prime}$ from the domain $(0,1)^D$ utilizing a space-filling design to ensure adequate coverage of the parameter space. Specifically, we use a Latin hypercube design (\cite{article}) of a prespecified size to generate $D$ dimensional vectors of correlation parameters.
    
    \item[Step 2:] Retain only those vectors $\bm{\rho}'$ for which the induced matrix $\Sigma_{\bm{\rho}'}$ is positive definite.
\end{itemize}
\end{procedure}

\begin{figure}[htbp]
    \centering
    \includegraphics[height=8.5cm]{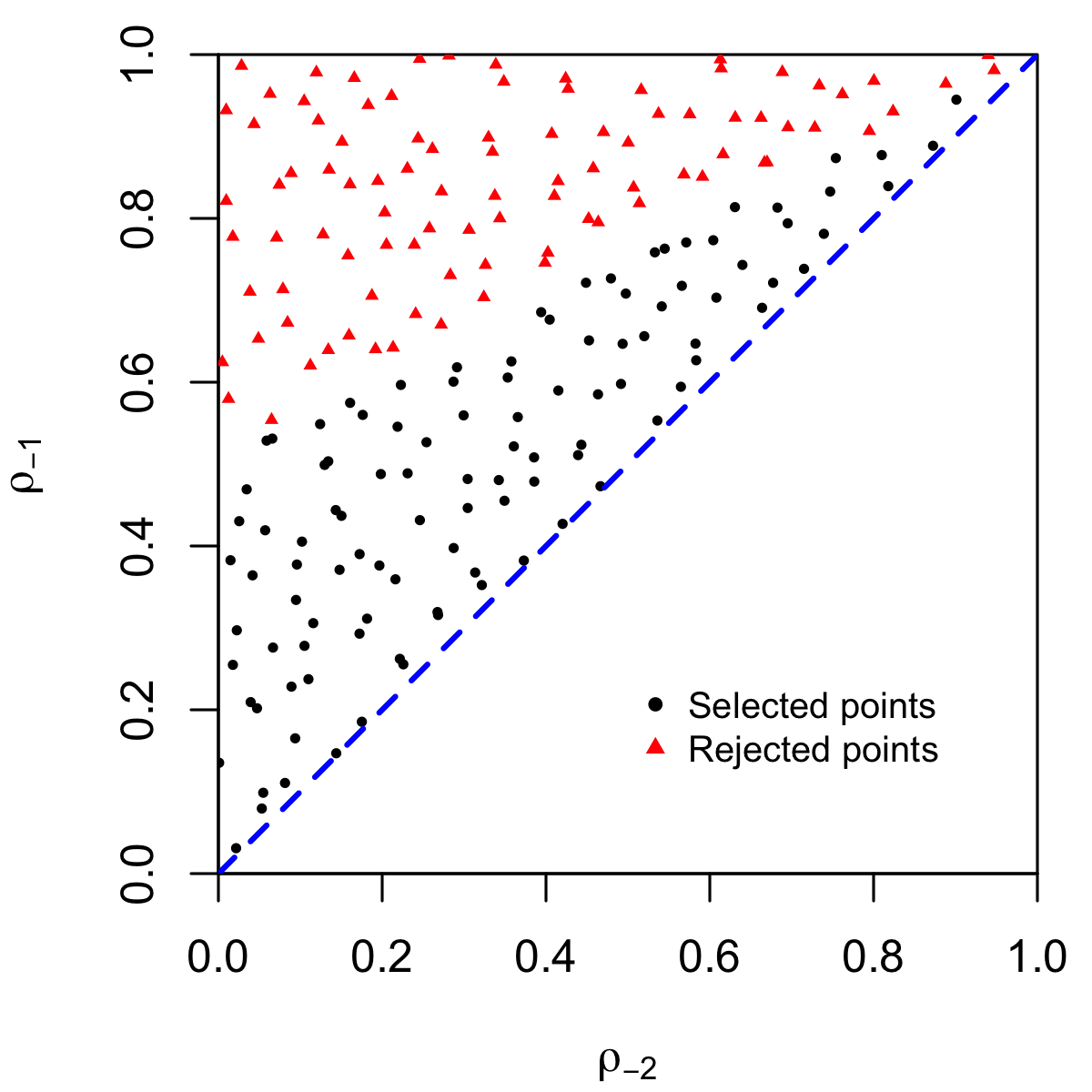}
    \caption{
    Illustration of the space-filling procedure using Latin
    hypercube design (LHD) for $K=2$.
    A total of 200 points are generated from the parameter space
    $[0,1]\times[0,1]$ using LHD.
    The coordinates of each point are then arranged to satisfy
    $\rho_{-1}>\rho_{-2}$.
    The black circles represent the accepted points, for which
    the resulting correlation matrix $\Sigma$ is positive definite,
    whereas the red triangles represent the rejected points,
    for which $\Sigma$ is not positive definite.
    }
    \label{fig:2factor_space_filling}
\end{figure}

While this approach provides a general framework for sensitivity analysis, the number of parameters $D = \binom{J}{2}$ grows rapidly as $K$, the number of factors, increases. Consequently, identifying parameter sets that yield positive definite matrices becomes computationally prohibitive. To mitigate this dimensionality problem, we can impose structural constraints on the sensitivity matrix, thereby reducing the effective number of free parameters. We consider the following constrained structures:

\begin{itemize}    
    \item[Case 1:] We impose a compound symmetric structure on $\Sigma$ (i.e, all of the off-diagonal elements are equal). By reducing the matrix to a single shared correlation parameter and varying it across its valid range, we can systematically assess its impact on the estimated factorial effects. For this particular structure, we also consider small negative values of the correlation parameter in our data analysis.
    
    \item[Case 2:] We propose an intuitive structure driven by the similarity of factor combinations. Specifically, we constrain the correlations among the latent variables $(r_1,\cdots,r_J)$ to be constant for any pair $(r_j,r_{j^{\prime}})$ that shares the same number of common factor levels. Note that each $r_j$ corresponds to a potential outcome $Y(j)$, where $j$ is an index that represents the combination of treatments $\{z_1,z_2,\cdots,z_K\}$ of $K$ factors.
    
    Let $\boldsymbol{z} = \{z_1,z_2,\cdots,z_K\}$ and $\boldsymbol{z}^{\prime} = \{z_1^{\prime},z_2^{\prime},\cdots,z_K^{\prime}\}$ corresponding to indices $j$ and $j^{\prime}$, represent two factor combinations with $m$ dissimilar factor levels, and thus $K-m$ matching factors. In other words, the Hamming distance between $\boldsymbol{z}$ and $\boldsymbol{z}^{\prime}$ is $m$. For example, in a $2^2$ design, the treatment combinations $01$ and $11$ have one dissimilar factor level corresponding to the first factor, and a match for the second factor. We denote the correlation between the respective latent variables $(r_j,r_{j^{\prime}})$ as
    \[
    \text{Cor}(r_j,r_{j^{\prime}}) = \rho_{-m},
    \]
    with the constraint
    \[ 1 = \rho_0 \ge \rho_{-1} \ge \rho_{-2} \ge \cdots \ge \rho_{-K} \]
    
    For $K=2$, the constrained structure of $\Sigma$ is illustrated in Table \ref{tab:sigma_k2}, and for $K=3$, $\Sigma$ is given in \eqref{eq:supp_sigma_3} in the supplementary section.
    
    \begin{table}[htpb]
        \centering
        \renewcommand{\arraystretch}{1.8} 
        \setlength{\arraycolsep}{10pt} 
        
        $
        \begin{array}{|c|c|c|c|c|}
        \hline
         & \substack{r_1 \\ 00} & \substack{r_2 \\ 01} & \substack{r_3 \\ 10} & \substack{r_4 \\ 11} \\
        \hline
        \substack{r_1 \\ 00} & 1 & \rho_{-1} & \rho_{-1} & \rho_{-2} \\
        \hline
        \substack{r_2 \\ 01} & \rho_{-1} & 1 & \rho_{-2} & \rho_{-1} \\
        \hline
        \substack{r_3 \\ 10} & \rho_{-1} & \rho_{-2} & 1 & \rho_{-1} \\
        \hline
        \substack{r_4 \\ 11} & \rho_{-2} & \rho_{-1} & \rho_{-1} & 1 \\
        \hline
        \end{array}
        $
        
        \caption{Structure of $\Sigma$ for $K=2$}
        \label{tab:sigma_k2}
    \end{table}
    
    We reduce the number of correlation parameters from $D=\binom{J}{2}$ to $K$ by imposing the structure described before. As described before in Procedure \ref{Space filling method}, here we generate varied values for the parameters $\rho_{-m}$'s using Latin hypercube design coupled with acceptance-rejection sampling to ensure positive definiteness. Although the acceptance-rejection step ensures positive definiteness of the resulting correlation matrices, the retained design points need not preserve the exact space-filling properties of the original Latin hypercube design. Reduction of the dimension of the parameter space from $\binom{J}{2}$ to exactly $K$ significantly reduces the computational burden. 
\end{itemize}
We illustrate the space-filling exploration procedure for $K=2$ in a
two-dimensional parameter space of the correlation parameters
$\rho_{-1}$ and $\rho_{-2}$ in Figure~\ref{fig:2factor_space_filling}.

\section{Real data example: application to audit study} \label{sec:real data example}

\cite{Libgober2020} used a completely randomized $2^3$ factorial design to conduct an audit experiment to determine whether black and white individuals face equal barriers in acquiring legal services from lawyers. Requests for representation from potential clients who claimed to be wrongfully accused of driving under influence (DUI) were sent to $N=96$ lawyers selected from the California bar directory. Three factors associated with the sender of the requests - race (black/white), gender (female/male) and income (low/high) - were signaled in the emails. Each lawyer received an email that incorporated one of the eight possible level combinations of the three factors: 000, 001, 010, 011, 100, 101, 110, 111. The outcome of interest was binary, taking value 1 if the lawyer responded to the email and 0 otherwise. The observed outcomes from the experiment are summarized in Table \ref{tab:lawyer_outcomes1}. Recall from Table \ref{tab:summary factorial_outcomes} that $n_{j1}$ and $n_{j0}$ respectively denote the number of responses and non-responses among $N_j$ lawyers who received treatment $j \in \{1, \ldots, 8\}$.

\begin{table} [htbp]
\centering \footnotesize
\caption{Summary of observed outcomes from \cite{Libgober2020} experiment} \label{tab:lawyer_outcomes1}
\begin{tabular} {c|c|c|c|c|c|c|c|c}
       & \multicolumn{8}{c}{Treatment combination ($j$)}  \\
Measure & 1: $000$ & 2: $001$ & 3: $010$ & 4: $011$ & 5: $100$ & 6: $101$ & 7: $110$ & 8: $111$ \\ \hline
$N_j$              &  12     &   12  &  12 & 12 & 12 & 12 & 12  & 12   \\ \hline
$n_{j1}$          &  2  & 2 & 2 & 3 & 5 & 2 & 5 & 6 \\ \hline
$n_{j0}$          &  10 & 10 & 10 & 9 & 7 & 10 & 7 & 6 \\ \hline
\end{tabular}
\end{table}

\begin{figure}[h]
    \centering
    \includegraphics[width=1.0 \linewidth]{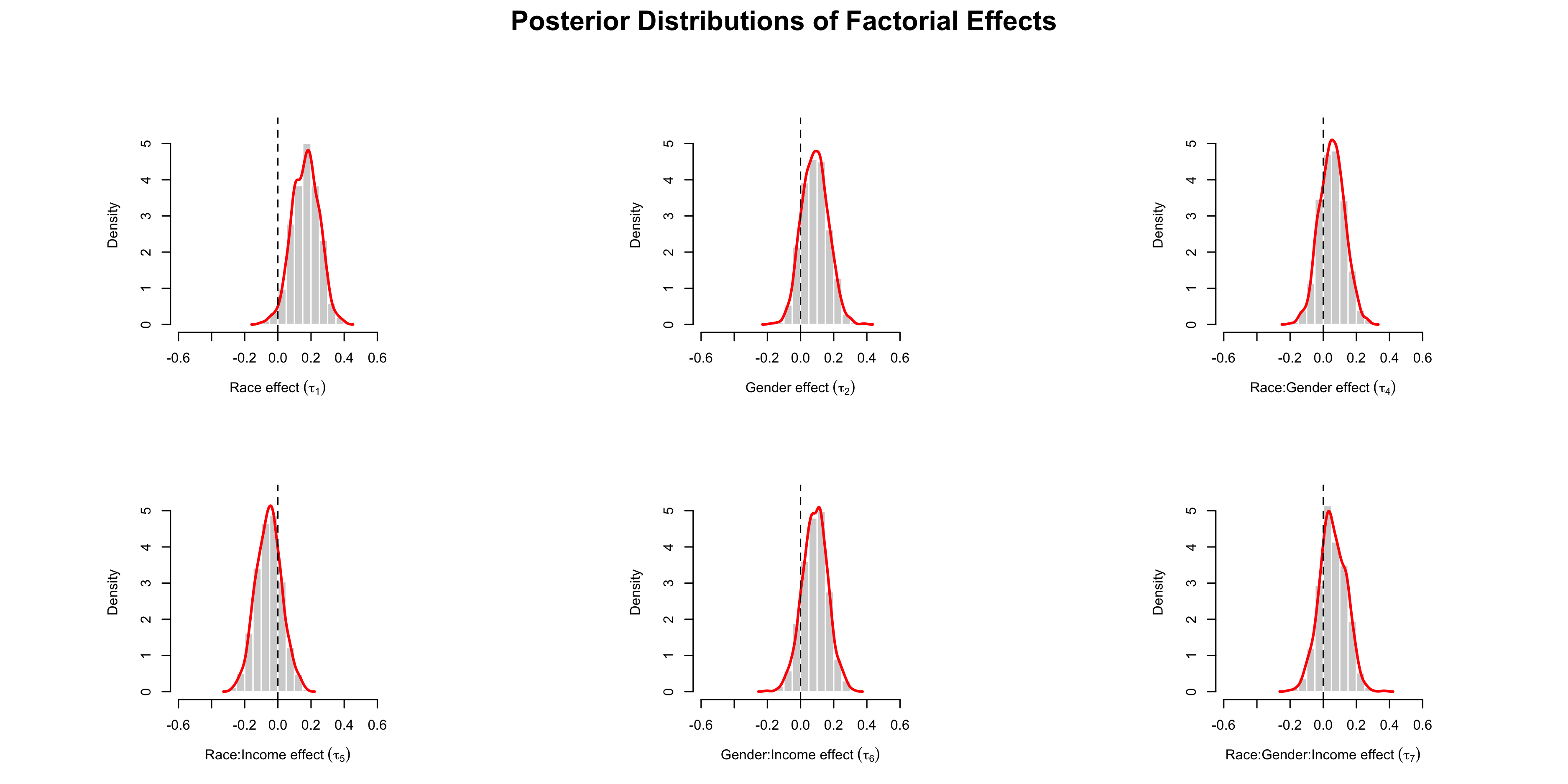}
    \caption{Posterior distributions of six factorial effects}
    \label{fig:factorial_posterior}
\end{figure}

\cite{PLD2026} analyzed the data from this experiment using a Neymanian design-based asymptotic methodology. Here we re-analyze the data using the proposed Bayesian methodology using the Beta-Bernoulli model for the potential outcomes described in Section \ref{ss:Bayes_2K}. We postulate a Beta(1,1) or uniform prior for all parameters $\pi_j = \Pr(Y_i(j)=1)$. Under the assumption of independence of potential outcomes, the posterior distributions of six factorial effects (except the main effect of income, which is the smallest in magnitude) based on $M=1000$ imputations are shown in Figure \ref{fig:factorial_posterior}. This figure, along with the summary statistics shown in Table \ref{tab:summary_effects} suggests that race has the largest effect, and is the only factorial effect in which the 95\% posterior credible interval does not contain zero. The results in Table \ref{tab:summary_effects} are consistent with those in \cite{PLD2026}, where the main effect of race was found to be the only significant effect with a two-sided $p$-value of 0.04.

\begin{table}[ht]
\centering
\begin{tabular}{|l|cccccc|}
  \hline
 & Min. & Median & Mean & Max. & 2.5\% Qu & 97.5\% Qu\\ 
  \hline
    Race & -0.1042 & 0.1693 & 0.1667 & 0.3984 & 0.0103 & 0.3126 \\ 
  Gender & -0.1771 & 0.0859 & 0.0881 & 0.3828 & -0.0574 & 0.2423 \\ 
  Income & -0.2786 & -0.0247 & -0.0219 & 0.2422 & -0.1667 & 0.1458 \\ 
  Race:Gender & -0.1979 & 0.0521 & 0.0528 & 0.2917 & -0.0911 & 0.1980 \\ 
  Race:Income & -0.2760 & -0.0560 & -0.0561 & 0.1693 & -0.2135 & 0.1016 \\ 
  Gender:Income & -0.2031 & 0.0859 & 0.0867 & 0.3229 & -0.0703 & 0.2370 \\ 
  Race:Gender:Income & -0.2083 & 0.0521 & 0.0572 & 0.3672 & -0.1042 & 0.2109 \\ 
   \hline
\end{tabular}
\caption{Summary of posterior distributions of factorial effects assuming independence among the potential outcomes.} 
\label{tab:summary_effects}
\end{table}

We now demonstrate the proposed sensitivity analysis on the race effect, varying the sensitivity matrix based on the two strategies described under Case 1 and Case 2. Simultaneously, to also examine sensitivity of the inferential results with respect to the prior distributions, we consider six possible prior settings for $\pi_j$, $j=1, \ldots, 8$ as shown in Table \ref{tab:priors}.

\begin{table}[htbp]
\small \centering 
\begin{tabular}{c|c|l} \hline
Prior number & Prior distributions & Comments \\ \hline
P1 & $\pi_j \sim \text{Beta}(1,1)$ for $j=1, \ldots, 8$ & Uniform priors, no prior effects assumed \\ \hline
P2 & $\pi_j \sim \text{Beta}(2,2)$ for $j=1, \ldots, 8$ & Symmetric around 1/2, no prior effects assumed \\ \hline
P3 & $\pi_j \sim \text{Beta}(3,2)$ for $j=1, \ldots, 8$ & Negatively skewed, no prior effects assumed \\ \hline
P4 & $\pi_j \sim \text{Beta}(2,3)$ for $j=1, \ldots, 8$ & Positively skewed, no prior effects assumed \\ \hline
P5 & $\pi_j  \sim \left \{ \begin{array}{cc} \text{Beta}(1,2), & j=1, \ldots, 4 \\ \text{Beta}(2,1), & j=5, \ldots, 8 \end{array} \right.$
& Assumes strong prior effect of race \\ \hline
P6 & $\pi_j  \sim \left \{ \begin{array}{cc} \text{Beta}(2,2.5), & j=1, \ldots, 4 \\ \text{Beta}(2.5,2), & j=5, \ldots, 8 \end{array} \right.$ 
& Assumes mild prior effect of race \\ \hline
\end{tabular}
\caption{Prior distributions considered in the sensitivity analysis} \label{tab:priors}
\end{table}

\begin{figure}[htbp]
    \centering
    \includegraphics[width=1 \linewidth]{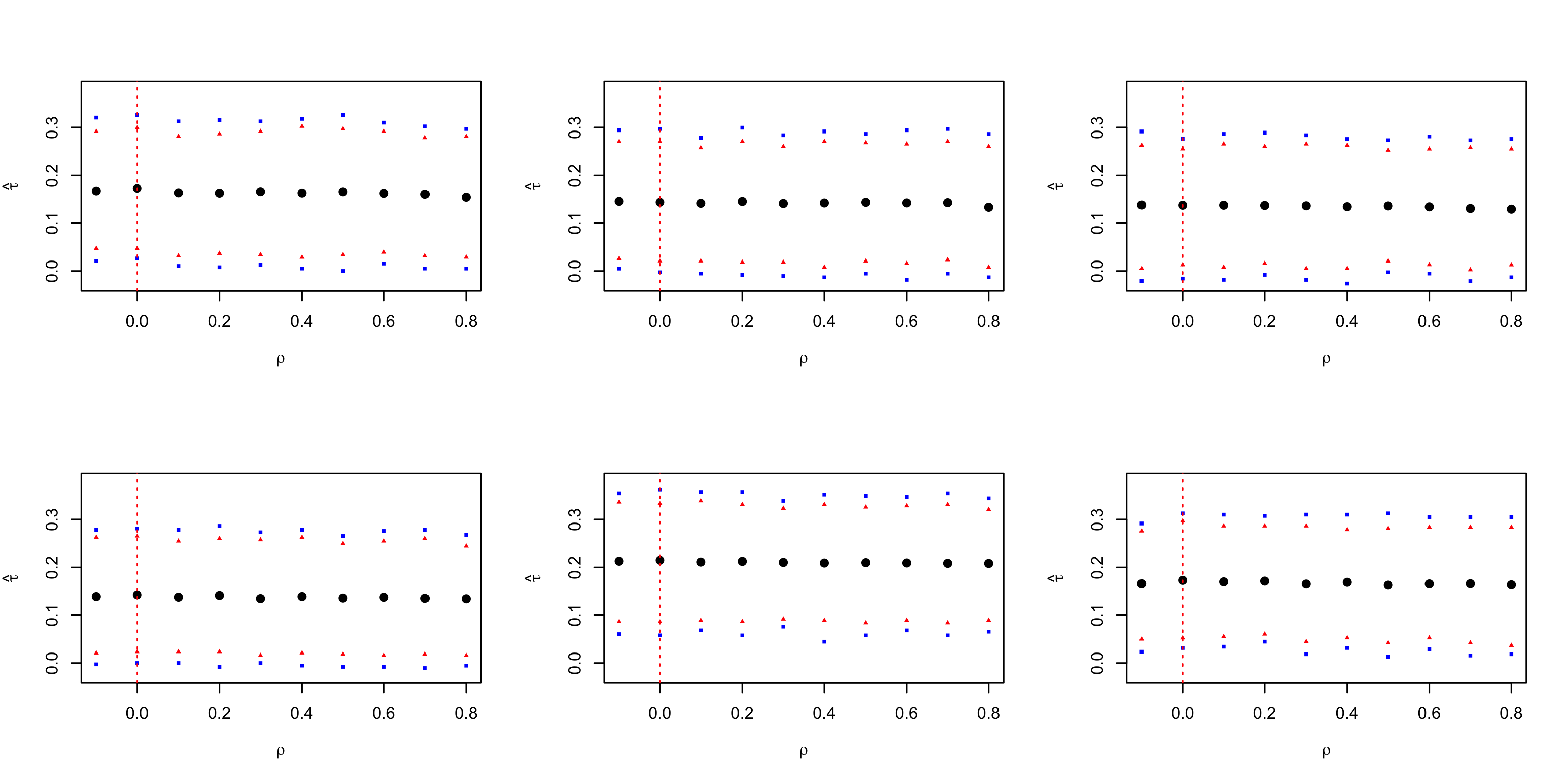}
    \caption{Point estimates (black) with 95\% (blue points) and 90\% (red points) posterior intervals for the race effect for different correlation parameters $\rho$ under Case 1 corresponding to six different Beta priors. The six panels correspond to the following prior
    specifications shown in Table \ref{tab:priors}, arranged from left to right and top to bottom: (i) P1 (ii) P2 (iii) P3 (iv) P4 (v) P5 and (vi) P6.
    }
    \label{fig:case1_diffpriors}
\end{figure}

Figure \ref{fig:case1_diffpriors} shows the posterior point estimates along with 95\% and 90\% posterior intervals for the main effect of race for several choices of the sensitivity matrix $\mathbf{\Sigma}$ for Case 1 where the matrix is characterized by only one sensitivity parameter $\rho$. Varying parameter $\rho$ in the interval $[-0.1, 0.8]$, we find that the conclusion effectively remains the same for all the choices. The results also do not appear to be particularly sensitive to the choice of the prior distributions except for prior P5, which assumes a large prior effect of race (equal to 1/3), which is reflected in the posterior distribution.

For Case 2, the sensitivity matrix $\Sigma$ is characterized by three parameters $\rho_{-1}$, $\rho_{-2}$ and $\rho_{-3}$. We use Procedure \ref{proc:space-filling} to generate vectors $\bm{\rho} = (\rho_{-1},\rho_{-2}, \rho_{-3})^{\T}$ that create a space-filling design in $(0,1)^3$ with two constraints: positive definiteness of $\Sigma$ and $\rho_{-1} \ge \rho_{-2} \ge \rho_{-3}$. Table \ref{tab:CI for race varrying rho1,2,3} in the supplementary material presents 16 correlation settings, comprising the independence setting, three compound 
symmetric settings, and 12 feasible design points 
generated using the space-filling procedure.

\begin{figure}[htbp]
    \includegraphics[width=1 \linewidth]{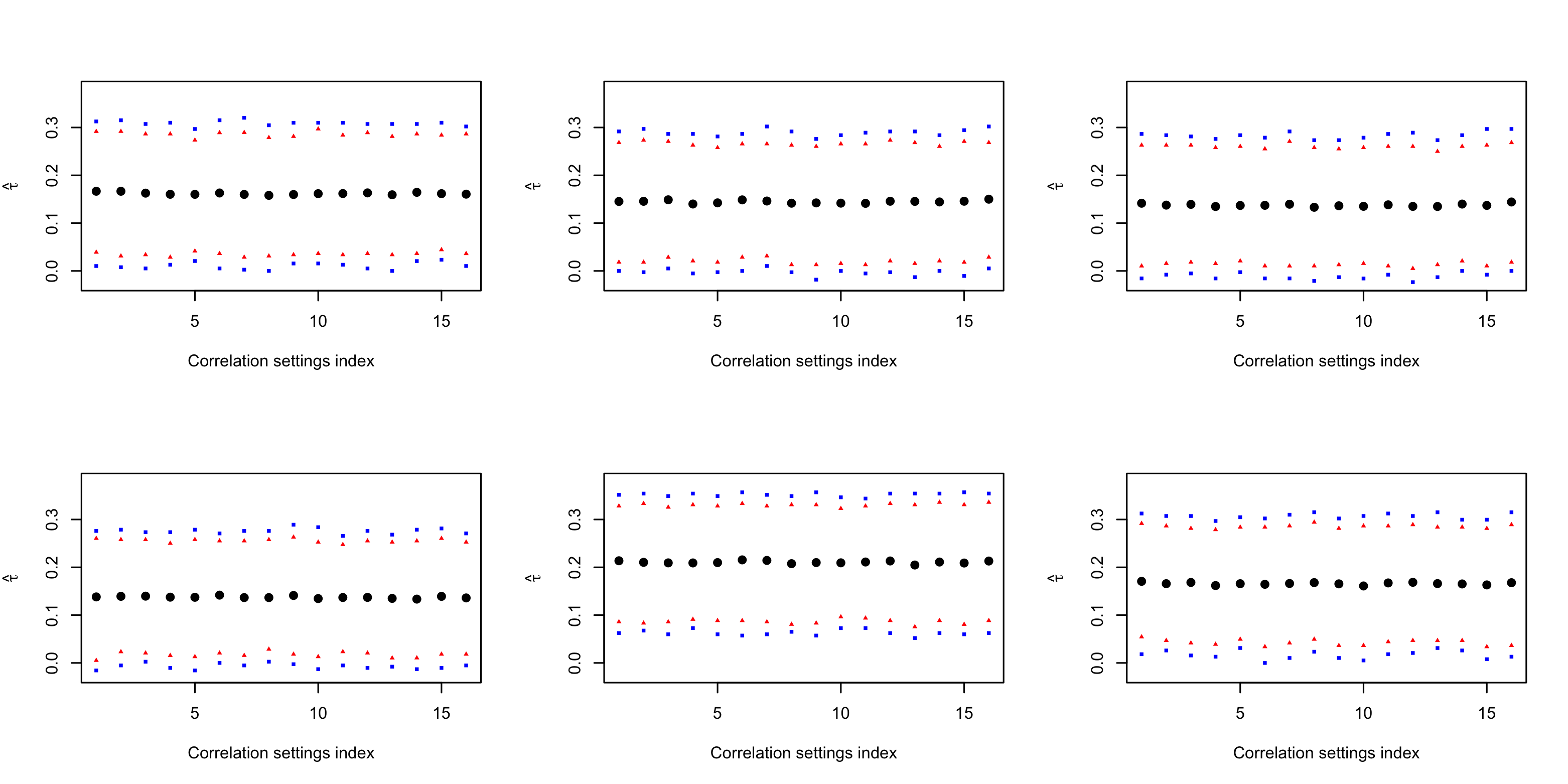}
    \caption{Point estimates with 95\% and 
    90\% credible intervals for the race effect under different 
    sensitivity matrices indexed on the horizontal axis. The first 
    setting corresponds to the identity matrix of order 8, the next 
    three correspond to compound symmetric matrices with constant 
    correlations 0.1, 0.2, and 0.6, respectively, and the remaining 
    12 correspond to matrices constructed using the space-filling 
    choices of correlation parameter vectors. All 16 correlation 
    settings are listed in Table 
    \ref{tab:CI for race varrying rho1,2,3} of the supplementary 
    materials. The six panels correspond to the prior specifications 
    shown in Table \ref{tab:priors}, arranged from left to right 
    and top to bottom: (i) P1, (ii) P2, (iii) P3, (iv) P4, 
    (v) P5, and (vi) P6.}
    \label{fig:Race_case2}
\end{figure}

Figure \ref{fig:Race_case2} shows the posterior point estimates for the main effect of race along with their 95\% and 90\% posterior intervals for 16 choices of the sensitivity matrix $\mathbf{\Sigma}$ for Case 2, where the matrix is of the form \eqref{eq:supp_sigma_3} in the supplementary material. Similar to Case 1, neither varying the sensitivity matrix in the constrained space defined by Case 2 nor changing the Beta prior seems to substantially alter the posterior 
point estimates, suggesting robust evidence for a positive 
main effect of race across the considered sensitivity 
settings.

\section{Discussion and concluding remarks} \label{sec:discussion}

Although in this manuscript we focused on finite population inference, the proposed approach can be used to realize another advantage of the Bayesian approach, which is its ability to support separate analyses for the finite (study) population and a superpopulation from which the study population can be assumed to be randomly sampled. We note that for binary treatments, superpopulation counterparts of the ATE $\tauFP$ can be defined as $\tauSP = \E[Y(1) - Y(0)] = \pi_1 - \pi_0$ for binary treatments, whereas for $2^K$ factorial experiments, superpopulation factorial effects can be defined as contrasts of $\pi_j$'s, $j=1, \ldots, J$. This analysis can follow in a straightforward manner from the posterior distributions of the $\pi_j$'s and does not depend on the unknown dependence structure among the potential outcomes.

The Bayesian approach also easily permits superpopulation and finite population inference for nonlinear causal estimands common for binary outcomes. Such estimands include the causal risk ratio (CRR) and causal odds ratio (COR) considered by \cite{dingdasgupta2016} for two-armed experiments and the logarithmic factorial effects (logFE) and logit factorial effects (logitFE) defined by \cite{PLD2026}.

Interesting topics for future research include determining Bayesian optimal designs that extend the work of \cite{ravichandran2023optimal} from the design-based framework to a Bayesian framework with binary outcomes and determination of sample sizes necessary to detect significant effects under the proposed Bayesian framework. Development of efficient algorithms to sample from the constrained space of positive definite covariance matrices will facilitate implementation of the sensitivity analysis for factorial experiments under more general structures of covariance matrices. 

\bigskip

\noindent \textbf{Acknowledgement}: This research was partially supported by National Science Foundation grant SES 2217522.
Any opinions, findings, conclusions, or recommendations expressed in this material are those of the authors and do not necessarily reflect the views of the National Science Foundation.


\bibliographystyle{apalike}
\bibliography{samplesize}

@book{dasguptarubin2026,
  title     = {Introduction to Modern Randomization-Based Design and Analysis for Causal Inference},
  author    = {Dasgupta, Tirthankar and Rubin, Donald B.},
  year      = {2026},
  publisher = {Chapman and Hall/CRC},
  address   = {Boca Raton, FL},
  isbn      = {9780367500986}
}

@article{bissler2013everolimus,
  title={Everolimus for angiomyolipoma associated with tuberous sclerosis complex or sporadic lymphangioleiomyomatosis ({EXIST-2}): a multicentre, randomised, double-blind, placebo-controlled trial},
  author={Bissler, John J and Kingswood, J Christopher and Radzikowska, El{\.z}bieta and others},
  journal={The Lancet},
  volume={381},
  number={9869},
  pages={817--824},
  year={2013},
  publisher={Elsevier},
  doi={10.1016/S0140-6736(12)61767-X},
  pmid={23312829}
}

@article{LiDingMealli2023,
    author = {Li, Fan and Ding, Peng and Mealli, Fabrizia},
    title = {Bayesian causal inference: a critical review},
    journal = {Philosophical Transactions of the Royal Society A: Mathematical, Physical and Engineering Sciences},
    volume = {381},
    number = {2247},
    pages = {20220153},
    year = {2023},
    month = {03},
    issn = {1364-503X},
    doi = {10.1098/rsta.2022.0153},
    url = {https://doi.org/10.1098/rsta.2022.0153},
    eprint = {https://royalsocietypublishing.org/rsta/article-pdf/doi/10.1098/rsta.2022.0153/1327492/rsta.2022.0153.pdf},
}

@article{Libgober2020,
	Author = {Libgober, B.},
	Journal = {Lewis \& Clark L. Rev.},
	Title = {Getting A Lawyer While Black: A Field Experiment},
	Volume = {24},
	pages = {53--108},
	year = {2020}
}

@article{DPR2015,
	Author = {Dasgupta, T. and Pillai, N. and Rubin, D.R.},
	Journal = {Journal of the Royal Statistical Society (Series B)},
	Volume = {77},
	Number = {4},
	Pages = {727--753},
	Publisher = {},
	Title = {{Causal Inference for $2^{K}$ factorial designs by using potential outcomes}},
	Year = {2015}}

@article{dingdasgupta2016,
	Author = {Ding, Peng and Dasgupta, Tirthankar},
	Journal = {Journal of the American Statistical Association},
	Title = {A potential tale of two by two tables from completely randomized experiments},
	Volume = {111},
     Pages = {157–-168},
	Year = {2016}}

@article{rubin1978,
  title={Bayesian Inference for Causal Effects: The Role of Randomization},
  author={Rubin, Donald B},
  journal={Annals of Statistics},
  volume={6},
  number={1},
  pages={34--58},
  year={1978}
}

@article{rubin1980,
  title={Randomization analysis of experimental data: The Fisher randomization test comment},
  author={Rubin, Donald B},
  journal={Journal of the American Statistical Association},
  volume={75},
  number={371},
  pages={591--593},
  year={1980},
  publisher={JSTOR}
}

@article{Freedman2008a,
	Author = {D A Freedman},
	Journal = {Advances in Applied Mathematics},
	Pages = {180--193},
	Title = {On regression adjustments to experimental data},
	Volume = {40},
	Year = {2008}}

@article{Freedman2006,
	Author = {D A Freedman},
	Journal = {Evaluation Review},
	Pages = {691--713},
	Title = {Statistical models for causation: What inferential leverage do they provide?},
	Volume = {30},
	Year = {2006}}

@article{Abadie2020,
	Author = {Abadie, A. and Athey, S. and Imbens, G. W. and Wooldridge, J. M.},
	Journal = {Econometrica},
	Pages = {265--296},
	Title = {Sampling-based versus design-based uncertainty in regression analysis},
	Volume = {88},
	Year = {2020}}

@article{Olsen2013,
	Author = {Olsen, R. and Orr, L. and Bell, S. and Stuart, E.},
	Journal = {Journal of Policy Analysis and Management},
	Pages = {107–121},
	Title = {External validity in policy evaluations that choose sites purposively},
	Volume = {32},
	Year = {2013}}

@misc{ravichandran2023optimal,
      title={Optimal allocation of sample size for randomization-based inference from $2^K$ factorial designs}, 
      author={Arun Ravichandran and Nicole E. Pashley and Brian Libgober and Tirthankar Dasgupta},
      year={2023},
      eprint={2306.12394},
      archivePrefix={arXiv},
      primaryClass={stat.ME}
}

@misc{PLD2026,
      title= {Analysis and sample-size determination for $2^K$ audit experiments with binary response and application to identification of effect of racial discrimination on access to justice}, 
      author={ANicole E. Pashley and Brian Libgober and Tirthankar Dasgupta},
      year={2026},
      eprint={https://arxiv.org/abs/2503.10591},
      archivePrefix={arXiv},
      primaryClass={stat.ME}
}

@book{santner2003design,
  title     = {The Design and Analysis of Computer Experiments},
  author    = {Santner, Thomas J. and Williams, Brian J. and Notz, William I.},
  year      = {2003},
  publisher = {Springer},
  address   = {New York},
  series    = {Springer Series in Statistics},
  doi       = {10.1007/978-1-4757-3799-8}
}

@article{article,
author = {McKay, M. and Beckman, Richard and Conover, William},
year = {1979},
month = {05},
pages = {239-245},
title = {Comparison of Three Methods for Selecting Values of Input Variables in the Analysis of Output from a Computer Code},
volume = {21},
journal = {Technometrics},
doi = {10.1080/00401706.1979.10489755}
}

@book{nelsen2006copulas,
  author    = {Nelsen, Roger B.},
  title     = {An Introduction to Copulas},
  edition   = {2},
  year      = {2006},
  publisher = {Springer},
  series    = {Springer Series in Statistics},
  doi       = {10.1007/0-387-28678-0}
}

@book{joe2014dependence,
  author    = {Joe, Harry},
  title     = {Dependence Modeling with Copulas},
  year      = {2014},
  publisher = {Chapman and Hall/CRC},
  series    = {Monographs on Statistics and
               Applied Probability}
}

@article{lu2019bayesian,
  title   = {On finite-population Bayesian inferences for
             {$2^K$} factorial designs with binary outcomes},
  author  = {Lu, Jiannan},
  journal = {arXiv preprint arXiv:1803.04499},
  year    = {2019}
}

@article{oman2009binary,
  title   = {Easily simulated multivariate binary distributions
             with given positive and negative correlations},
  author  = {Oman, Samuel D.},
  journal = {Computational Statistics \& Data Analysis},
  volume  = {53},
  number  = {4},
  pages   = {999--1005},
  year    = {2009},
  publisher = {Elsevier}
}


\section{Supplementary materials} \label{sec:supp}

\subsection*{Proof of Lemma \ref{lem:expected_ATE_copula}}

By definition, the finite-population average treatment
effect can be expressed as
\[
N\tau^{\mathrm{FP}}
=
n_{11}-n_{01}
+\sum_{i:W_i=0}Y_i(1)
-\sum_{i:W_i=1}Y_i(0).
\]
For notational simplicity, write
$\pi_{11}=\pi_{11}(\pi_0,\pi_1,\rho)$ and
$\Delta_\rho=\Delta_\rho(\pi_0,\pi_1)$ throughout
the proof.

Using the conditional distributions of the missing
potential outcomes, we obtain
\begin{equation}
    \begin{aligned}
    &\mathbb E\left[
    \sum_{i:W_i=0}Y_i(1)
    \mid\mathcal D,\pi_0,\pi_1,\rho
    \right]\\
    &=
    n_{01}\frac{\pi_{11}}{\pi_0}
    +n_{00}\frac{\pi_1-\pi_{11}}{1-\pi_0}\\
    &=
    N_0\pi_1+
    \Delta_\rho
    \frac{n_{01}-N_0\pi_0}{\pi_0(1-\pi_0)}.
    \end{aligned}
    \label{Exp_Y1_givenD,pi,rho}
\end{equation}
Similarly,
\begin{equation}
    \begin{aligned}
    &\mathbb E\left[
    \sum_{i:W_i=1}Y_i(0)
    \mid\mathcal D,\pi_0,\pi_1,\rho
    \right]\\
    &=
    n_{11}\frac{\pi_{11}}{\pi_1}
    +n_{10}\frac{\pi_0-\pi_{11}}{1-\pi_1}\\
    &=
    N_1\pi_0+
    \Delta_\rho
    \frac{n_{11}-N_1\pi_1}{\pi_1(1-\pi_1)}.
    \end{aligned}
    \label{Exp_Y0_givenD,pi,rho}
\end{equation}

Combining \eqref{Exp_Y1_givenD,pi,rho} and \eqref{Exp_Y0_givenD,pi,rho} gives
\begin{align*}
&\mathbb E[
\tau^{\mathrm{FP}}
\mid\mathcal D,\pi_0,\pi_1,\rho]\\
&=
\frac{n_{11}-n_{01}+N_0\pi_1-N_1\pi_0}{N}\\
&\quad+
\frac{\Delta_\rho}{N}
\left[
\frac{n_{01}-N_0\pi_0}{\pi_0(1-\pi_0)}
-
\frac{n_{11}-N_1\pi_1}{\pi_1(1-\pi_1)}
\right],
\end{align*}
which establishes \eqref{eq:expected_ATE_copula}.

\subsection*{Proof of Corollary \ref{cor:copula_indep}}

Since $\Delta_{\rho} = 0$ when $\rho=0$ for all $\pi_0, \pi_1$,
\begin{align} \label{eq:rho_equalto_zero}
\mathbb E[
\tau^{\mathrm{FP}}
\mid\mathcal D,\pi_0,\pi_1,\rho=0]
= \frac{n_{11}-n_{01}+N_0\pi_1-N_1\pi_0}{N}. 
\end{align}

Under the
independent Beta priors, the posterior distributions are
\[
\pi_j\mid\mathcal D
\sim
\operatorname{Beta}
(n_{j1}+\alpha_j,n_{j0}+\beta_j),
\qquad j=0,1.
\]
Expectation for Beta distribution gives
\[
\mu_j
=
\mathbb E(\pi_j\mid\mathcal D)
=
\frac{n_{j1}+\alpha_j}
{N_j+\alpha_j+\beta_j},
\] 

From \eqref{eq:rho_equalto_zero}, by the law of iterated expectation,
\begin{align*}
\mathbb E[
\tau^{\mathrm{FP}}
\mid\mathcal D,\rho=0]
&= \frac{n_{11}-n_{01}+N_0 \mu_1 -N_1 \mu_0}{N} \\
&= \frac{n_{11}- n_{01}}{N} + \frac{N_0}{N} \left( \frac{n_{11} + \alpha_1}{N_1 + \alpha_1 + \beta_1} \right) - \frac{N_1}{N} \left( \frac{n_{01} + \alpha_0}{N_0 + \alpha_0 + \beta_0}\right)  \\
&\approx \frac{n_{11}- n_{01}}{N} + \frac{N_0 n_{11}}{N N_1} - \frac{N_1 n_{01}}{N N_0} \quad \mbox{(by the stated condition)} \\
&= \frac{N_1 \widehat{p}_1 - N_0 \widehat{p}_0 + N_0 \widehat{p}_1 - N_1 \widehat{p}_0}{N} \\
&= \frac{N(\widehat{p}_1 - \widehat{p}_0)}{N} = \widehat{p}_1 - \widehat{p}_0 = \widehat{\tau}.
\end{align*}

\subsection*{Proof of Corollary \ref{cor:ATE_Neyman}}

Substituting
$\pi_0=\widehat p_0=n_{01}/N_0$ and
$\pi_1=\widehat p_1=n_{11}/N_1$ in \eqref{eq:expected_ATE_copula}
makes the term involving $\Delta_\rho$ vanish.
Consequently,
\begin{align*}
\mathbb E[
\tau^{\mathrm{FP}}
\mid\mathcal D,\widehat p_0,\widehat p_1,\rho]
=
\frac{n_{11}-n_{01}
+N_0\widehat p_1-N_1\widehat p_0}{N}
=
\widehat p_1-\widehat p_0
=\widehat{\tau},
\end{align*}
for every $\rho\in(-1,1)$.

\subsection*{Proof of Theorem \ref{thm:expected_ATE_copula}}

We now establish the asymptotic result. Define the function
\[
h_j(p)
=
\frac{n_{j1}-N_jp}{p(1-p)}.
\]

\color{black}

From \eqref{eq:expected_ATE_copula}, by the law of iterated expectation,
\begin{equation}
\begin{aligned}
&\mathbb E[
\tau^{\mathrm{FP}}\mid\mathcal D,\rho
]-\widehat{\tau}\\[6pt]
&=
\underbrace{
\frac{N_0}{N}(\mu_1-\widehat p_1)
-\frac{N_1}{N}(\mu_0-\widehat p_0)
}_{A_N}\\[8pt]
&\quad+
\underbrace{
\frac{1}{N}
\mathbb E\left[
\Delta_\rho(\pi_0,\pi_1)
\{h_0(\pi_0)-h_1(\pi_1)\}
\mid\mathcal D,\rho
\right]
}_{B_N(\rho)}.
\end{aligned}
\label{diff exp_taufp and tau hat}
\end{equation}
Since
\[
\mu_j-\widehat p_j
=
\frac{
\alpha_j-(\alpha_j+\beta_j)\widehat p_j
}{
N_j+\alpha_j+\beta_j
},
\]
and the prior hyperparameters are fixed,
$\mu_j-\widehat p_j=O(N_j^{-1})$.
As $N_0/N$ and $N_1/N$ are bounded away from zero, i.e, 
\[
0<c\le\frac{N_0}{N},\frac{N_1}{N}\le1
\]
Hence the term $A_N$ in \eqref{diff exp_taufp and tau hat} is $O(N^{-1})$.

It remains to bound the final expectation term
$B_N(\rho)$. Let $g_j(\cdot)$ denote the posterior
Beta density of $\pi_j$. Since $\pi_0$ and $\pi_1$
are independent a posteriori, we can write
\begin{align*}
&\mathbb E\left[
\Delta_\rho
\{h_0(\pi_0)-h_1(\pi_1)\}
\mid\mathcal D,\rho
\right]\\
&=
\int_0^1\int_0^1
\Delta_\rho(p_0,p_1)
\{h_0(p_0)-h_1(p_1)\}\\
&\qquad\qquad\times
g_0(p_0)g_1(p_1)\,dp_0\,dp_1.
\end{align*}

We first consider the term involving $h_0(p_0)$.
Recall that
\[
g_0(p)
=
\frac{
p^{n_{01}+\alpha_0-1}
(1-p)^{n_{00}+\beta_0-1}
}{
B(n_{01}+\alpha_0,n_{00}+\beta_0)
}.
\]
Differentiating the posterior Beta density gives
\begin{align*}
g_0'(p)
&=
\left[
\frac{n_{01}+\alpha_0-1}{p}
-\frac{n_{00}+\beta_0-1}{1-p}
\right]g_0(p)\\
&=
\left[
h_0(p)
+\frac{\alpha_0-1}{p}
-\frac{\beta_0-1}{1-p}
\right]g_0(p).
\end{align*}

Therefore,
\begin{align*}
h_0(p)g_0(p)
&=
g_0'(p)\quad-
\left[
\frac{\alpha_0-1}{p}
-\frac{\beta_0-1}{1-p}
\right]g_0(p).
\end{align*}

Substituting this identity into the integral,
we obtain
\begin{align*}
&\int_0^1
\Delta_\rho(p_0,p_1)
h_0(p_0)g_0(p_0)\,dp_0\\
&=
\int_0^1
\Delta_\rho(p_0,p_1)g_0'(p_0)\,dp_0\\
&\quad-
\int_0^1
\Delta_\rho(p_0,p_1)
\left[
\frac{\alpha_0-1}{p_0}
-\frac{\beta_0-1}{1-p_0}
\right]
g_0(p_0)\,dp_0.
\end{align*}

Applying integration by parts to the first
integral yields
\begin{align*}
&\int_0^1
\Delta_\rho(p_0,p_1)g_0'(p_0)\,dp_0\\
&=
\left[
\Delta_\rho(p_0,p_1)g_0(p_0)
\right]_{p_0=0}^{p_0=1}\\
&\quad-
\int_0^1
\frac{\partial\Delta_\rho(p_0,p_1)}
{\partial p_0}
g_0(p_0)\,dp_0.
\end{align*}

The boundary term vanishes because all four
observed cell counts and the Beta prior
hyperparameters are positive, ensuring that
$g_0(p)$ approaches zero at both endpoints.

Consequently,
\begin{align*}
&\int_0^1
\Delta_\rho(p_0,p_1)
h_0(p_0)g_0(p_0)\,dp_0\\
&=
-\int_0^1
\left[
\frac{\partial\Delta_\rho(p_0,p_1)}
{\partial p_0}
+
\Delta_\rho(p_0,p_1)
\left\{
\frac{\alpha_0-1}{p_0}
-\frac{\beta_0-1}{1-p_0}
\right\}
\right]g_0(p_0)\,dp_0.
\end{align*}

Similarly, applying integration by parts
with respect to $p_1$ gives
\begin{align*}
&\int_0^1
\Delta_\rho(p_0,p_1)
h_1(p_1)g_1(p_1)\,dp_1\\
&=
-\int_0^1
\left[
\frac{\partial\Delta_\rho(p_0,p_1)}
{\partial p_1}
+
\Delta_\rho(p_0,p_1)
\left\{
\frac{\alpha_1-1}{p_1}
-\frac{\beta_1-1}{1-p_1}
\right\}
\right]g_1(p_1)\,dp_1.
\end{align*}

For notational convenience, define
\[
a_j(p)
=
\frac{\alpha_j-1}{p}
-\frac{\beta_j-1}{1-p},
\qquad j=0,1.
\]

Combining the two integrals and expressing
the result as a posterior expectation,
we obtain
\begin{equation}
\begin{aligned}
&\mathbb E\left[
\Delta_\rho
\{h_0(\pi_0)-h_1(\pi_1)\}
\mid\mathcal D,\rho
\right]\\
&=
\mathbb E\Bigg[
\frac{\partial\Delta_\rho}{\partial\pi_1}
-
\frac{\partial\Delta_\rho}{\partial\pi_0}\quad+
\Delta_\rho
\{a_1(\pi_1)-a_0(\pi_0)\}
\;\Bigm|\;\mathcal D,\rho
\Bigg].
\end{aligned}
\label{exp_delta_times_h_j}
\end{equation}

Since the first partial derivatives of a copula
lie in $[0,1]$, it follows that
\begin{equation}
\left|
\frac{\partial\Delta_\rho}{\partial\pi_j}
\right|
\leq 1,
\qquad j=0,1. 
\label{bound partial derivative}
\end{equation}

Furthermore, the joint probability constraints
for binary potential outcomes imply
\[
|\Delta_\rho|
\leq \pi_j(1-\pi_j),
\qquad j=0,1.
\]
Therefore,
\begin{equation}
\begin{aligned}
|\Delta_\rho a_j(\pi_j)|
&\leq
|\Delta_\rho|
\left(
\frac{|\alpha_j-1|}{\pi_j}
+
\frac{|\beta_j-1|}{1-\pi_j}
\right)\\
&\leq
|\alpha_j-1|+|\beta_j-1|.
\end{aligned}
\label{bound delta_times_a_pi_j}
\end{equation}

Applying \eqref{bound partial derivative} and \eqref{bound delta_times_a_pi_j}, we obtain
\begin{align*}
&\left|
\mathbb E\left[
\Delta_\rho
\{h_0(\pi_0)-h_1(\pi_1)\}
\mid\mathcal D,\rho
\right]
\right|\\
&\leq
2+
\sum_{j=0}^{1}
\left(
|\alpha_j-1|+|\beta_j-1|
\right).
\end{align*}

Since the above bound is independent of
$N$ and $\rho$, the term $B_N(\rho)$ in \eqref{diff exp_taufp and tau hat} is uniformly $O(N^{-1})$.

Since both the terms $A_N$ and $B_N(\rho)$ in \eqref{diff exp_taufp and tau hat} are $O(N^{-1})$ we get
\[
\mathbb E(
\tau^{\mathrm{FP}}\mid\mathcal D,\rho
)
=
\widehat{\tau}+O(N^{-1}),
\]

uniformly over $\rho\in(-1,1)$.

\subsection*{Sensitivity analysis for the audit experiment under Case-2}

\begin{table}[ht]
\centering
\begin{tabular}{|c|c|c|c|c|c|c|}
  \hline
 & $\rho_{-3}$ & $\rho_{-2}$ & $\rho_{-1}$ & mean & lower\_2.5 & upper\_97.5 \\ 
  \hline
1 & 0.0000 & 0.0000 & 0.0000 & 0.1667 & 0.0103 & 0.3126 \\ 
   \hline
2 & 0.1000 & 0.1000 & 0.1000 & 0.1667 & 0.0077 & 0.3151 \\ 
   \hline
3 & 0.2000 & 0.2000 & 0.2000 & 0.1627 & 0.0052 & 0.3074 \\ 
   \hline
4 & 0.6000 & 0.6000 & 0.6000 & 0.1603 & 0.0130 & 0.3100 \\ 
   \hline
5 & 0.4170 & 0.5560 & 0.6749 & 0.1602 & 0.0208 & 0.2969 \\ 
   \hline
6 & 0.2425 & 0.2684 & 0.3857 & 0.1630 & 0.0052 & 0.3152 \\ 
   \hline
7 & 0.3010 & 0.4957 & 0.6081 & 0.1600 & 0.0026 & 0.3203 \\ 
   \hline
8 & 0.3483 & 0.6126 & 0.6543 & 0.1581 & 0.0000 & 0.3047 \\ 
   \hline
9 & 0.2055 & 0.4446 & 0.4765 & 0.1598 & 0.0156 & 0.3099 \\ 
   \hline
10 & 0.4836 & 0.4844 & 0.5368 & 0.1616 & 0.0156 & 0.3099 \\ 
   \hline
11 & 0.0819 & 0.4113 & 0.5016 & 0.1619 & 0.0130 & 0.3099 \\ 
   \hline
12 & 0.1577 & 0.1894 & 0.2996 & 0.1632 & 0.0051 & 0.3074 \\ 
   \hline
13 & 0.2223 & 0.4203 & 0.4346 & 0.1593 & 0.0000 & 0.3074 \\ 
   \hline
14 & 0.0475 & 0.2195 & 0.4432 & 0.1644 & 0.0206 & 0.3074 \\ 
   \hline
15 & 0.2807 & 0.3828 & 0.5541 & 0.1616 & 0.0234 & 0.3100 \\ 
   \hline
16 & 0.0456 & 0.0909 & 0.3148 & 0.1606 & 0.0104 & 0.3021 \\ 
   \hline
\end{tabular}
\caption{Point estimates and endpoints of the credible intervals of the Race effect under prior specification P1 for different values of $\rho_{-1},\rho_{-2},\rho_{-3}$. The first setting corresponds to the identity matrix, the next three correspond to compound symmetric matrices and the remaining 12 correspond to Hamming distance based matrices.} 
\label{tab:CI for race varrying rho1,2,3}
\end{table}

Each row of Table \ref{tab:CI for race varrying rho1,2,3} yields one correlation matrix of the following form:
\begin{equation}
\Sigma = \left [
\begin{array}{cccccccc}
1 & \rho_{-1} & \rho_{-1} & \rho_{-2} & \rho_{-1} & \rho_{-2} & \rho_{-2} & \rho_{-3} \\
 & 1 & \rho_{-2} & \rho_{-1} & \rho_{-2} & \rho_{-1} & \rho_{-3} & \rho_{-2} \\
 & & 1 & \rho_{-1} & \rho_{-2} & \rho_{-3} & \rho_{-1} & \rho_{-2} \\
 & & & 1 & \rho_{-3} & \rho_{-2} & \rho_{-2} & \rho_{-1} \\
 & & & & 1 & \rho_{-1} & \rho_{-1} & \rho_{-2} \\
 & & & & & 1 & \rho_{-2} & \rho_{-1}\\
 & & & & & & 1 & \rho_{-1}\\
 & & & & & & & 1 \\
\end{array}
\right] \label{eq:supp_sigma_3}
\end{equation}

\end{document}